\documentclass[ notitlepage,amsmath,amssymb,preprintnumbers,superscriptaddress,nofootinbib,aps,prd,floatfix]{revtex4-2}
\usepackage{braket}

\usepackage[compat=1.1.0]{tikz-feynman}
\usepackage{slashed}
\usepackage{multirow}

\usepackage{soul}
\usepackage{comment}

\usepackage[T1]{fontenc}
\usepackage{natbib}
\usepackage{graphicx}
\usepackage{amsmath,mathrsfs}
\usepackage{feynmf,hyperref} 
\usepackage{subfigure}
\usepackage{color,xcolor}

\usepackage{float}

\newcommand{\tr}{\operatorname{tr}}
\newcommand{\re}[1]{\operatorname{Re}[#1]}
\newcommand{\im}[1]{\operatorname{Im}[#1]}

\newcommand{\ANP}{\mathcal{A}_{\rm NP}}
\newcommand{\ASM}{\mathcal{A}_{\rm SM}^{\rm sing}}

\newcommand{\sumall}{\overline{\sum}^{\raisebox{-1.2ex}{$\textstyle\prime$}}}

\usepackage{ulem}

\begin{document}
\begin{abstract}
Resonance searches in the $t\bar t$ channel at the LHC  are a primary probe of new heavy scalars, but they are complicated by the interference of the signal with the large QCD continuum $gg\to t\bar t$. We study how this signal-background interference influences both the resonance line shape and CP-violating spin observables of the $t\bar t$ pair. We find that the CP-violating observables can significantly enhance the sensitivity of scalar searches in parameter regions that are otherwise difficult to probe, especially when the interference is sizable. To illustrate this, we consider a heavy scalar with CP-violating couplings to the top quark and  gluons, including both the top quark loop and effective dimension-five $Sgg$ contact operators. 
Integrated over an invariant mass window around the resonance, the interference is always negative, so the scalar can appear as a reduced peak, a pure dip, or leave essentially no imprint in the mass window.
Without interference, CP violation only manifests as the conventional decay azimuthal correlation of the $t\bar t$ pair, driven by the CP phase of the top Yukawa coupling. 
The interference between the resonance and SM background generates an additional CP-violating observable, the net polarization asymmetry between the top quark and antiquark.
This asymmetry survives even for a CP-conserving top Yukawa coupling and is directly sensitive to CP violation in the gluon
sector.
Using quantum tomography measurements of top quark pairs with LHC Run 2 data by CMS, we show that the two CP-violating observables are complementary to each other and to the total cross section. 
We demonstrate that, for several benchmark scenarios considered, by combining CP-even and CP-odd spin observables, together with the cross section, the HL-LHC can probe most of the parameter space, including regions where the scalar is invisible in the invariant mass spectrum.
\end{abstract}

\title{Enhancing $t\bar t$ Resonance Searches with CP Violation and Quantum Tomography}
\author{Brian Batell}
\email{batell@pitt.edu}
\affiliation{PITT PACC, Department of Physics and Astronomy,\\ University of Pittsburgh, 3941 O’Hara St., Pittsburgh, PA 15260, USA}

\author{Morgan Cassidy}
\email{MEC400@pitt.edu}
\affiliation{PITT PACC, Department of Physics and Astronomy,\\ University of Pittsburgh, 3941 O’Hara St., Pittsburgh, PA 15260, USA}

\author{Kun Cheng}
\email{kun.cheng@pitt.edu}
\affiliation{PITT PACC, Department of Physics and Astronomy,\\ University of Pittsburgh, 3941 O’Hara St., Pittsburgh, PA 15260, USA}

\author{Arnab Dasgupta}
\email{arnabdasgupta@pitt.edu}
\affiliation{PITT PACC, Department of Physics and Astronomy,\\ University of Pittsburgh, 3941 O’Hara St., Pittsburgh, PA 15260, USA}

\author{Ian M. Lewis}
\email{ian.lewis@ku.edu}
\affiliation{
Department of Physics and Astronomy, University of Kansas, Lawrence, Kansas, 66045 USA
}

\preprint{PITT-PACC-2626}
\maketitle

\vspace{-10pt}
\tableofcontents

\section{Introduction}

Searches for new resonances remain one of the most direct strategies for discovering physics beyond the Standard Model (SM) at the Large Hadron Collider (LHC). Heavy scalars are particularly well motivated targets, as the extensions of the Higgs doublet are tightly connected to many basic questions in the SM such as the nature of electroweak symmetry breaking, the dark matter puzzle, and the origin of neutrino masses.
An extended scalar sector is also a natural home for new sources of CP violation, which opens new windows for the origin of the matter-antimatter asymmetry. 
Viable scenarios such as electroweak baryogenesis require additional CP-violating interactions near the weak scale~\cite{Morrissey:2012db}, of which CP-violating couplings between a new scalar and the top quark are a prototypical example~\cite{Espinosa:2011eu,Huang:2015bta,Huang:2018aja}. Establishing the CP properties of a new scalar, and not only its mass and couplings, is therefore an important goal of resonance searches.

Since the top quark has by far the largest coupling to the electroweak symmetry breaking sector, a heavy scalar with $m_S > 2m_t$ may be expected to have a large branching ratio into $t\bar t$ pairs~\cite{Djouadi:2005gj,Craig:2015jba}, with gluon fusion  its leading production mode at the LHC. The resonant process $gg\to S\to t\bar t$ is therefore a primary discovery channel, and the ATLAS and CMS collaborations have searched for heavy scalar and pseudoscalar bosons in the $t\bar t$ final state~\cite{ATLAS:2017snw,CMS:2019pzc,ATLAS:2024vxm,CMS:2025dzq}. Resonance searches in this channel, however, face a distinctive complication: the signal can
interfere with the large QCD continuum $gg\to t\bar t$. For a narrow resonance the squared resonant amplitude dominates near the peak, but the relative size of the interference grows with the total width of the scalar.  
With a large imaginary part of the $ggS$ vertex, the interference can become comparable to, or even larger than, the resonant contribution. This situation arises naturally in the $t\bar t$ channel due to the large SM $gg\to t\bar t$ background.

Contrary to the usual expectation of a
Breit-Wigner peak on top of a smooth background, when the interference is sizable it can substantially reshape the resonance in the $t\bar t$ invariant mass spectrum~\cite{Gaemers:1984sj,Dicus:1994bm,Frederix:2007gi,Jung:2015gta,Bernreuther:2015fts,Gori:2016zto,Djouadi:2016ack,Hespel:2016qaf,Carena:2016npr,Bernreuther:2017yhg,BuarqueFranzosi:2017jrj,Basler:2019nas,Djouadi:2019cbm,Banfi:2023udd,Anuar:2024qsz,Bahl:2025you,Djouadi:2026iff}. When the resonant amplitude is in phase with the continuum, apart from the phase of the Breit-Wigner propagator, the interference produces a peak-and-dip structure~\cite{Hespel:2016qaf,Carena:2016npr,Djouadi:2019cbm,Bahl:2025you}. A nontrivial relative phase, generated for instance by the absorptive part of the top quark loop contribution to $gg\to S$ above the $t\bar t$ threshold, can instead turn the signal into a pure dip~\cite{Gaemers:1984sj,Dicus:1994bm,Jung:2015gta,Banfi:2023udd} or even cancel the resonant contribution altogether so that the scalar leaves essentially no visible imprint on the spectrum, a situation referred to as ``nothingness''~\cite{Jung:2015gta}. 
More generally, dip signatures and dedicated strategies to search for them have also been discussed in Refs.~\cite{Bai:2014fkl,BaronMoreno:2026pjr}.

The interference affects not only the invariant mass distribution, but also the spin state of the produced $t\bar t$ pair~\cite{Frederix:2007gi,Barger:2011pu,Maltoni:2024tul,Bahl:2026ama}. Since the top quark decays before it hadronizes, its spin information is transferred to the angular distributions of its decay products, so that the top and antitop polarizations and their spin correlations are experimentally accessible. The LHC has now entered a ``quantum era'' of top quark pairs~\cite{Afik:2020onf,Fabbrichesi:2021npl,Severi:2021cnj,Aoude:2022imd,Fabbrichesi:2022ovb,Afik:2022kwm,Afik:2022dgh,Han:2023fci,Aguilar-Saavedra:2022uye,Dong:2023xiw,Cheng:2023qmz,Cheng:2024btk,Han:2024ugl,Afik:2026pxv,Han:2026woa}, with entanglement observed by both ATLAS~\cite{ATLAS:2023fsd} and CMS~\cite{CMS:2024pts}, and complete quantum tomography measured differentially in the $t\bar t$ invariant mass~\cite{CMS:2024zkc}.
These spin observables provide handles on a new resonance that are complementary to the cross section~\cite{Maltoni:2024tul,Bahl:2026ama}. In particular, the spin density matrix contains CP-odd entries that vanish in the SM at leading order, and therefore offer direct probes of CP-violating scalar
couplings~\cite{Lamba:2026jfm,Erdogan:2026cbe}.

In this work, we study how signal-background interference impacts both the resonance line shape and the CP-violating spin observables in $t\bar t$ production, and conversely, how these CP-violating observables can be used in resonant searches. We consider a heavy scalar $S$ with CP-even and CP-odd couplings to the top quark. We also include effective dimension-five $Sgg$ contact interactions alongside the top quark loop, so that the size and phase of the $gg\to S$ amplitude are not fixed by the top Yukawa coupling. The CP properties of the scalar are then characterized by two phases, $\xi_t$ and $\xi_g$, in the top quark and gluon sectors, respectively.

Without the interference, CP violation in the resonant process manifests itself as an antisymmetric spin correlation of the $t\bar t$ pair, accessible through the azimuthal angle asymmetry of the top decay products, which is driven by the phase $\xi_t$ of the top Yukawa coupling.
The interference with the QCD continuum introduces an additional relative phase between the CP-even and CP-odd $t\bar t$ spin states through the phase of the Breit-Wigner propagator, and generates a net polarization asymmetry between the top quark and antiquark, which is also a CP-violating observable~\cite{Schmidt:1992et,Bernreuther:1993hq,Bernreuther:1998qv,Kao:1999kj}.
This CP-violating observable survives even in the absence of CP violation in the top Yukawa coupling, and is directly sensitive to CP violation in the gluon sector.
Moreover, both CP-violating observables carry information beyond the total cross section, which can remain sensitive to the scalar even when the interference renders it nearly invisible in the invariant mass spectrum. We assess the LHC sensitivity to these effects using the CMS quantum tomography measurements of top quark pairs with Run-2 data~\cite{CMS:2024zkc}, and also estimate improvement in reach possible at the HL-LHC. We find that both CP-violating observables play important roles in the search for new scalars and are complementary in probing the CP phases. In particular, we identify scenarios in which, owing to large signal-background interference, the CP-violating observables are more sensitive to the scalar than the total cross section.
  
The remainder of this paper is organized as follows. The model setup and helicity amplitudes are introduced in Section~\ref{sec:model}. Then we focus on the interference effects in Section~\ref{sec:interference}, where we investigate in detail the resonance line shape of total cross section and both CP-violating spin observables.
We estimate the sensitivity with current Run 2 data, together with projections for the HL-LHC, in Section~\ref{sec:exp} and we conclude in Section~\ref{sec:Conclusion}.

\section{Model and conventions}
\label{sec:model}

\subsection{Effective Couplings}
\begin{figure}[h]
    \centering
    \begin{tikzpicture}[baseline=(v1.base)]
      \begin{feynman}
        \vertex (e1)  at (-2.,  1) {$g$};
        \vertex (e2)  at (-2., -1) {$g$};
        \vertex (e3)  at (-1.,  0.6);
        \vertex (e4)  at (-1., -0.6);
        \vertex (v1)  at (0,    0.0);
        \vertex (v2)  at (1.2,    0);
        \vertex (o1)  at (2.4,    0.8){$t$};
        \vertex (o2)  at (2.4,    -0.8){$\bar t$};
        \diagram* {
          (e1) -- [gluon](e3),
          (e2) -- [gluon](e4),
          (e3) -- [fermion,edge label'=$t$] (v1) -- [fermion] (e4)-- [fermion](e3),
          (v1) -- [scalar,edge label=$S$] (v2),
          (o2) -- [fermion](v2)--[fermion](o1)
        };
      \end{feynman}
    \end{tikzpicture}
    \quad
    \begin{tikzpicture}[baseline=(v1.base)]
      \begin{feynman}
        \vertex (e1)  at (-1.2,  0.8) {$g$};
        \vertex (e2)  at (-1.2, -0.8) {$g$};
        \vertex (v1)  at (0,    0.0);
        \vertex (v2)  at (1.2,    0);
        \vertex (o1)  at (2.4,    0.8){$t$};
        \vertex (o2)  at (2.4,    -0.8){$\bar t$};
        \diagram* {
          (e1) -- [gluon] (v1)[blob],
          (v1)-- [gluon] (e2),
          (v1) -- [scalar,edge label=$S$] (v2),
          (o2) -- [fermion](v2)--[fermion](o1)
        };
      \end{feynman}
    \end{tikzpicture}
    \caption{Heavy scalar contribution to the $t\bar t$ production.}
    \label{fig:SignalFeynmanDiag}
\end{figure}
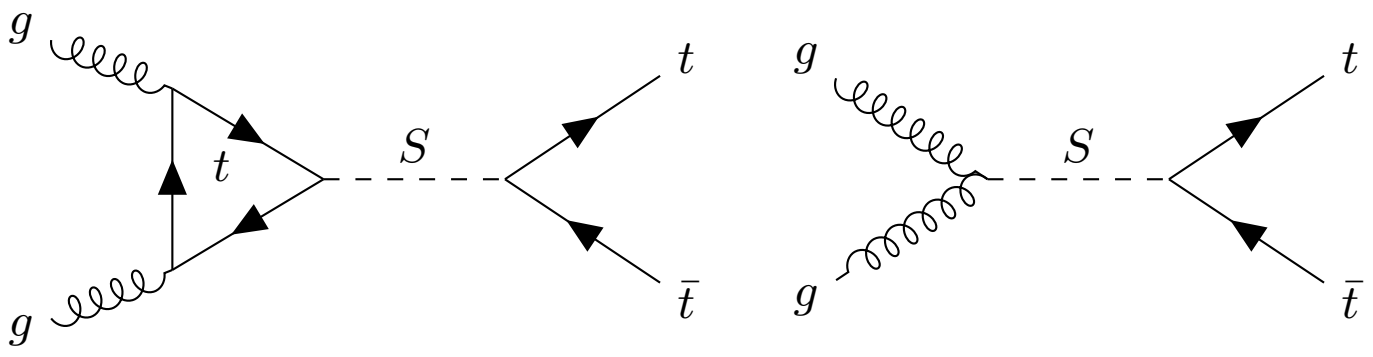

A heavy scalar $S$ can contribute to $t\bar t$ production at the LHC through the following Feynman diagrams in Fig.~\ref{fig:SignalFeynmanDiag}.

\noindent 
We consider the $St\bar t$ and $Sgg$ couplings in the following simplified model
\begin{equation}\label{eq:Lagrangian}
    \mathcal{L}\supset \frac{\alpha_s}{4\pi}\frac{c_g}{\Lambda} S GG - \frac{\alpha_s}{4\pi}\frac{\tilde c_g}{\Lambda} S G\tilde G + \frac{v}{ \sqrt{2} \Lambda} c_t\, S\bar t t + i \frac{v}{ \sqrt{2} \Lambda} \tilde{c}_t\, S \bar t\gamma_5 t,
\end{equation}
where $v=246$ GeV and we denote the scalar mass by $m_S$.
Both couplings arise from dimension-five operators. The $Sgg$ contact interactions can be generated by one-loop exchange of heavy colored particles in a UV theory. For convenience we include the factor $\alpha_s/4\pi$ in the effective $Sgg$ couplings to account for the loop factors in the UV theory, so that the two diagrams in Fig.~\ref{fig:SignalFeynmanDiag} are of the same order in $g_s$.
The Yukawa couplings can instead come from the operator $\frac{\lambda_t}{\Lambda}S\bar{Q}_{3L}\tilde{\Phi}t_R + h.c.$. This operator can be generated at tree level in a UV theory, for example by integrating out vector-like quarks or an additional scalar doublet coupled to $S$. 
The complex coupling $\lambda_t$ leads to both CP even and odd couplings, with $c_t=\re{\lambda_t}$ and  $\tilde c_t=\im{\lambda_t}$. The complex phase $\xi_t$ of $\lambda_t$ is the CP-violating phase in the top quark sector, and we define
\begin{equation}
    (c_t, \tilde c_t) = \kappa_t(\cos\xi_t,\sin\xi_t),
\end{equation}
with $\kappa_t=|\lambda_t|$.
Similarly, for future convenience, we parametrize the CP phase in the contact coupling of $Sgg$ as
\begin{equation}
(c_g, \tilde c_g) = \kappa_g(\cos\xi_g,\sin\xi_g).
\end{equation}
Here, for simplicity, we assume that mixing between $S$ and the SM Higgs boson is negligible, so that $S$ dominantly couples to the gluon and top quarks. Allowing such mixing would introduce additional $S\to VV$ decay modes and broaden the parameter space where the interference effect is large. Such mixing would also alter Higgs phenomenology~\cite{Adhikari:2020vqo}. Neglecting scalar mixing allows us to focus exclusively on the phenomenology of new CP violation sources in a scalar $t\bar{t}$ resonance. The new CP-violating interactions of the scalar generically lead to new contributions to electric dipole moments, which can provide complementary constraints, see for example Ref.~\cite{DiLuzio:2020oah}.

The effective vertex between $S$ and gluons, including both the top loop contribution and the bare couplings in Fig.~\ref{fig:SignalFeynmanDiag}, is given by
\begin{equation}
    \begin{tikzpicture}[baseline=(v1.base)]
      \begin{feynman}
        \vertex (v1)  at (0,    0.0);
        \vertex (v2)  at (1.2,    0);
        \vertex (e1)  at (-1.2,  0.8) {\(p_1^\mu\)};
        \vertex (e2)  at (-1.2, -0.8) {\(p_2^\nu\)};
        \diagram* {
          (e1) -- [gluon] (v1),
          (v1) -- [gluon] (e2),
          (v1) -- [scalar,edge label=$S$] (v2),
        };
      \end{feynman}
    \end{tikzpicture}~~=~~
    i \delta^{ab} {\frac{\alpha_s}{\pi}}\left[\frac{c_g'}{\Lambda} \left(p_1^\nu p_2^\mu-(p_1\cdot p_2)g^{\mu\nu}\right) -  \frac{\tilde{c}_g'}{\Lambda} \epsilon^{\mu\nu\sigma\rho}p_{1\sigma}p_{2\rho}\right] \, ,
\end{equation}
where $(p_1+p_2)^2=m_S^2$ and
\begin{subequations}
\begin{eqnarray}
    c_g' &=& c_g - \frac{v}{3\sqrt{2} m_t}c_t\,F(4 m_t^2/m_S^2) \, , \\
    \tilde{c}_g' &=& \tilde{c}_g - \frac{v}{2\sqrt{2} m_t}\tilde{c}_t\,\tilde{F}(4 m_t^2/m_S^2) \, ,
\end{eqnarray}
\end{subequations}
and the loop functions are~\cite{Gunion:1989we,Djouadi:2005gi}
\begin{subequations}
\label{eq:loopfunctions}
\begin{eqnarray}
    F(x) &=& \frac{3}{2} x( 1 + (1-x)f(x)) \, , \\
    \tilde{F}(x) &=& x f(x)\, ,
\end{eqnarray}
\end{subequations}
with
\begin{eqnarray}
    f(x) = \begin{cases}
    \arcsin^2\left(\frac{1}{\sqrt{x}}\right), \,\,\, x \geq1 \, , \\
     -\frac{1}{4}\left[\log\left(\frac{1 + \sqrt{1-x}}{1-\sqrt{1-x}}\right)- i\pi \right]^2, \,\,\, x < 1 \, .
    \end{cases}
\end{eqnarray}
The decay width of the scalar is $\Gamma_S=\Gamma_{S\to gg}+\Gamma_{S\to t\bar t}$ is given by 
\begin{subequations}\label{eq:decay_rates}
\begin{align}
    \Gamma_{S\to gg} & 
    =  \frac{\alpha_s^2 (N^2-1)}{64\pi^3} (|c_g'|^2+|\tilde{c}_g'|^2)  \frac{m_S^3}{\Lambda^2}, \\
    \Gamma_{S\to t\bar t}& 
    = \frac{\beta N}{8\pi}(\beta^2 c_t^2+\tilde{c}_t^2)  \frac{m_S v^2}{2\Lambda^2},
\end{align}
\end{subequations}
where $N=3$.
When the couplings $c_{g,t}$ are of the same order, the dominant decay channel is $t\bar t$ final state, with $\Gamma_{S\to gg}/\Gamma_{S\to t\bar t}\sim 2\alpha_s^2 m_S^2 /(3\pi^2 v^2\beta)$  and branching fraction to $gg$ less than $1\%$ for $m_S=500{\rm ~GeV}$.

\begin{figure}
    \centering
    \includegraphics[width=0.4\linewidth]{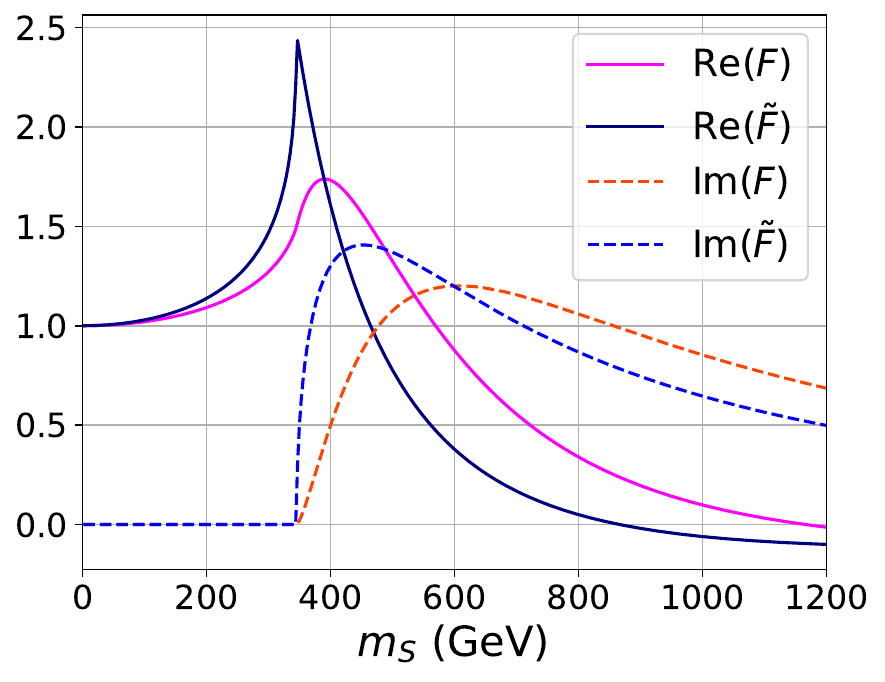}
    \caption{Real (solid) and imaginary (dashed) components of the scalar and pseudoscalar loop functions in   Eq.~\eqref{eq:loopfunctions} for different scalar masses. }
    \label{fig:loop_functions}
\end{figure}

The $gg\to S $ amplitudes $c_g'$ and $\tilde{c}_g'$ can become complex when including the top quark loop contribution,  which picks up a nonvanishing imaginary component for $m_S > 2 m_t$. The real and imaginary components of the loop functions are shown in Fig.~\ref{fig:loop_functions}. As we will discuss in detail in Section~\ref{sec:interference}, the resonant shape sensitively depends on the imaginary parts of $gg\to S$ amplitudes, i.e., on $\im{F}$ and $\im{\tilde F}$.

\subsection{Production Amplitudes}

We first lay out the production amplitudes relevant to the signal-background interference.
With $t\bar t$ produced from on-shell scalar decay, the resonant production only interferes with the color singlet part of the SM process.
After factorizing the color structure, the couplings, and the Breit-Wigner propagator, we parametrize the amplitude of $gg\to S \to t\bar t$ as $\mathcal{A}_{\rm NP}$:
\begin{equation}\label{eq:MnpFull}
\begin{aligned}
    \mathcal{M}_{\rm NP} &= \frac{\alpha_s \delta^{ab}\delta_{ij}}{\pi} \frac{\hat s}{\hat s-m_S^2+im_S\Gamma_S} \mathcal{A}_{\rm NP},
    \\
    \mathcal{A}_{\rm NP} &= -\frac{v}{\sqrt{2}\hat s\Lambda^2} [c_g'(p_1^\nu p_2^\mu - (p_1\cdot p_2)g^{\mu\nu})-\tilde{c}_g' \epsilon^{\mu\nu\sigma\rho}p_{1\sigma}p_{2\rho}]\varepsilon_{1\mu}\varepsilon_{2\nu} \times \bar u(p_t) (c_t+i\tilde{c}_t \gamma_5) v(p_{\bar t}).
\end{aligned}
\end{equation}
The SM amplitude of $gg\to t\bar t$ is given by
\begin{equation}
    \mathcal{M}_{\rm SM} = g_s^2\left[\frac{1}{N} \delta^{ab}\delta_{ij} \mathcal{A}^{\rm sing}_{\rm SM} +d^{abc}T^c_{ij}\mathcal{A}^{\rm sym}_{\rm SM}+i\,f^{abc}T^c_{ij}\mathcal{A}^{\rm asym}_{\rm SM}\right],
\end{equation}
where we denote the color singlet part as $\mathcal{A}^{\rm sing}_{\rm SM}$, the color octet parts as $\mathcal{A}^{\rm sym}_{\rm SM}$ and $\mathcal{A}^{\rm sym}_{\rm SM}$, $T^c$ is the $SU(3)_C$ fundamental representation matrix, $f^{abc}$ are the $SU(3)_C$ structure constants, and $d^{abc}$ is the symmetric tensor. The amplitudes with octet color structures are listed in Appendix~\ref{app:ggttAmplitude}.

The interference between $\mathcal{A}_{\rm SM}^{\rm sing}$ and $\mathcal{A}_{\rm NP}$ also depends on their spin structure. Therefore, we list the explicit forms of helicity amplitudes of $\mathcal{A}_{\rm SM}$ and $\mathcal{A}_{\rm NP}$ to examine the interference effect in the following.
For a clear picture of the CP-properties of $S$ production amplitudes, it is convenient to express the transition amplitudes $\mathcal{A}$ in terms of the following CP eigenstates:
\begin{align}
    \ket{\Psi^+} = \frac{1}{\sqrt{2}} (\ket{++}+\ket{--}), \qquad
    \ket{\Psi^-} = \frac{1}{\sqrt{2}} (\ket{++}-\ket{--}).
\end{align}
Here, $\ket{+}$ and $\ket{-}$ denote positive and negative helicity spin states, respectively, of the initial state gluon and of the final state quark. Additionally, $\ket{\Psi^+}$ and $\ket{\Psi^-}$ is a CP-even and CP-odd state, respectively.
The transition matrix, expanded in the CP eigenbasis of both the initial state gluon pair and the final state top quark pair, is listed in Table~\ref{tab:amplitudes}. 
The SM process $gg\to t\bar t$ is CP conserving and only connects the initial and final state with the same CP property, while the scalar can interact with both CP-even and CP-odd states via the couplings $c$ and $\tilde{c}$, respectively, leading to CP-violating amplitudes.

\begin{table}
\renewcommand{\arraystretch}{1.8}
    \centering
    \begin{tabular}{|c|c|c|c|c|}
    \hline
        gluon pair spin configuration & $t\bar t$ spin configuration &  ~~~~~$\mathcal{A}_{\rm NP}/(\frac{m_S v}{\sqrt{2}\Lambda^2})$~~~~~ & ~~~~~$\mathcal{A}_{\rm SM}^{\rm sing}$~~~~~ & CP properties  \\
    \hline
    \hline
        $\Psi^+_{gg}$ & $\Psi^+_{t\bar t}$ & $-\beta c_g' c_t$ & $\frac{2\beta\sqrt{1-\beta^2}}{\beta^2\cos^2\theta-1}$ & conserving \\ \hline
        $\Psi^+_{gg}$ & $\Psi^-_{t\bar t}$& $i c_g' \tilde c_t$ & 0 & violating \\ \hline
        \hline
        $\Psi^-_{gg}$ & $\Psi^+_{t\bar t}$ & $ -i \beta \tilde c_g' c_t$ & 0 & violating \\ \hline
        $\Psi^-_{gg}$ & $\Psi^-_{t\bar t}$& $ -\tilde c_g' \tilde c_t$ & $\frac{2\sqrt{1-\beta^2}}{\beta^2\cos^2\theta-1}$ & conserving \\
        \hline
        \hline
        \multicolumn{2}{|c|}{other helicity amplitudes}&0& $\cdots$ & conserving\\
        \hline
    \end{tabular}
    \caption{The transition amplitudes $\mathcal{A}(\ket{gg}\to\ket{t\bar t})$ from/to CP-even ($\Psi^+$) and CP-odd ($\Psi^-$) initial/final states. $\beta=\sqrt{1-(4m_t^2/\hat s)}$ is the top quark velocity in $t\bar t$ c.m. frame and $\theta$ is the scattering angle.
    }
    \label{tab:amplitudes}
\end{table}

As a spin-0 particle, the scalar $S$ is always produced from gluons with same helicity and decays to quark pairs with the same helicity, so there are only four non-zero amplitudes listed in Table~\ref{tab:amplitudes}.
The SM amplitudes can have other helicity configurations but these amplitudes do not contribute to the interference effect, and they serve as overall backgrounds together with the $q\bar q\to t\bar t$ process and the color octet parts of $gg\to t\bar t$.

\section{Signal-Background Interference}
\label{sec:interference}

In this section we focus on the interference between the new physics and the SM processes, which is often comparable with the new-physics-squared terms as introduced later.
The interference effect can contribute to both the total cross section and CP-violating observables: the total cross section only receives contributions from the interference between $\mathcal{A}_{\rm NP}$ and $\mathcal{A}_{\rm SM}$ in the same row of Table~\ref{tab:amplitudes} while CP-violating observables arise from the interference between different rows.

\begin{figure}
    \centering
    \includegraphics[width=0.33\linewidth]{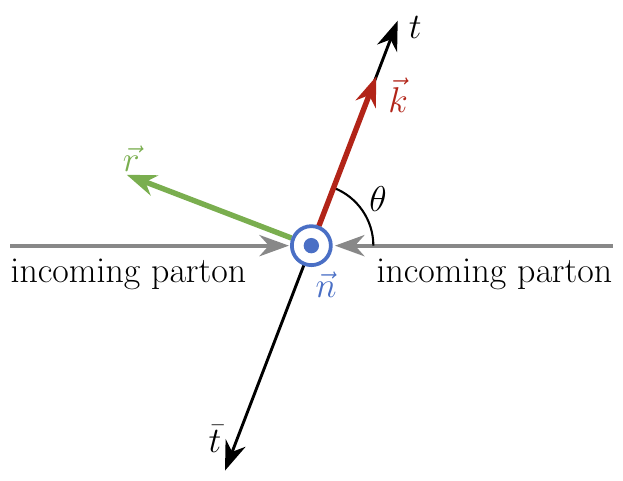}
    \caption{Helicity basis of $t\bar t$ in their c.m. frame. }
    \label{fig:helicity_basis}
\end{figure}

More explicitly, a comprehensive study of the CP violating observables in $t\bar t$ production can be conducted in terms of the spin density matrix.
The production density matrix of $t\bar t$ is defined as~\cite{Bernreuther:1993hq}
\begin{equation}\label{eq:production_density_matrix}
    R_{\alpha\bar\alpha,\alpha'\bar\alpha'}=\overline{\sum_{\lambda\bar\lambda,{\rm col}}} \mathcal{M}(g_{\lambda}g_{\bar\lambda}\to t_{\alpha}\bar t_{\bar \alpha})\mathcal{M}(g_{\lambda}g_{\bar \lambda}\to t_{\alpha'}\bar t_{\bar \alpha'})^* = 
    R_{\rm SM} +R_{\rm NP} +R_{\rm INT},
\end{equation}
where $\overline{\sum}$ denotes the average of the color and spin of initial state and the sum over final state color.  For simplicity, in the following we omit the top and antitop spin indices and write $R=\overline{\sum} \mathcal{M}\mathcal{M}^\dagger$ with the conjugate transpose acting on the final state spin space. 
The unnormalized density matrix $R$ is a 
$4\times 4$ Hermitian matrix, and can be expressed in the Pauli basis as
\begin{equation}\label{eq:DensitymatrixCij}
    R = \frac{A +B_i^t \sigma_i \otimes I_2 + B^{\bar t}_i I_2\otimes \sigma_i +C_{ij}\sigma_i\otimes\sigma_j}{4}, 
\end{equation}
where $i,j=1,2,3$ are summed over.  In the following, the indices $i,j$ are ordered in the helicity basis $(\hat r,\hat n,\hat k)$,  where $\hat{k}$ is the top momentum direction in $t\bar t$ c.m. frame and $\hat{n}$ is the normal direction of the scattering plane as shown in Fig.~\ref{fig:helicity_basis}.

In Eq.~\eqref{eq:DensitymatrixCij}, $A=\tr(R)$ is the squared amplitude summed over the final state spin in addition to the sums in Eq.~\eqref{eq:production_density_matrix},
\begin{equation}
    A=\sumall |\mathcal{M}|^2,
\end{equation}
where $\sumall$ denotes the average over the colors and spins of the initial state and the sum over the  colors and spins of the final state, to be distinguished from $\overline{\sum}$, which does not sum over the final state spins when calculating the spin density matrix.
$B_i^t$/$B_i^{\bar t}$ characterize the (unnormalized) polarization of $t$/$\bar t$, and $C_{ij}$ characterize the (unnormalized) spin correlation between $t$ and $\bar t$. Under CP-conjugation, the parameters transform as $B_i^t\leftrightarrow B_i^{\bar t}$ and $C_{ij}\leftrightarrow C_{ji}$.  The anti-symmetric term in the spin correlation
\begin{equation}
C_{ij}^-\equiv C_{ij}-C_{ji}
\end{equation}
and the polarization asymmetry
\begin{equation}
B^-_i\equiv B^t_i-B^{\bar t}_i
\end{equation}
are both CP-violating spin observables.
The squared amplitude $A$, the unnormalized polarization $B_i$ and spin correlation $C_{ij}$ are all functions of energy and scattering angle of the top quark. In the following we focus on the energy dependence and define 
\begin{equation}
    \bar A=\int_{-1}^{1} d\cos\theta  A
\end{equation}
and similarly $\bar B_i^{t}$, $\bar B_i^{\bar t}$ and $\bar C_{ij}$. The partonic total cross section is given by $\hat \sigma(\hat s) = \beta \bar A/(32\pi\hat s)$.

\subsection{Total Cross Section -- Dip or Peak}

We start by investigating the interference effects on the total cross section.  The squared amplitude of the $gg\to t\bar t$ process can be written as
\begin{equation}\label{eq:Msquare}
    \sumall |\mathcal{M}_{\rm NP}+\mathcal{M}_{\rm SM}|^2 = 
    \sumall \left(|\mathcal{M}_{\rm NP}|^2 + 
    |\mathcal{M}_{\rm SM}|^2 + \mathcal{M}_{\rm INT}^2 \right).
\end{equation}

The cross section contributed from the new-physics-squared term follows a Breit-Wigner distribution
\begin{eqnarray} \label{eq:NP_xs}
    \hat{\sigma}_{\rm NP}(gg\rightarrow t \bar{t}) &=& 
    \frac{\beta}{32\pi \hat s}\times
    a_{\rm NP}\times
    \frac{\hat{s}^2}{(m_S^2 - \hat{s})^2 + m_S^2\Gamma_S^2}  (|c_g'|^2 + |\tilde{c}_g'|^2)(\beta^2 c_t^2 +\tilde c_t^2), 
\end{eqnarray}
where the angular integral, EFT scales, and strong coupling constant are absorbed into a dimensionless factor 
\begin{equation}\label{eq:factor_aNP}
    a_{\rm NP}=
    \frac{3 {\alpha_s^2}}{32\pi^{2} }\frac{ v^2\hat{s}}{\Lambda^4}.
\end{equation}
The interference term exhibits a more complicated energy dependence, which can be decomposed into two terms as 
\begin{align}
    \label{eq:inteference_s_dependence}
    \sumall \mathcal{M}^2_{\rm INT} &= \sumall  (\mathcal{M}_{\rm SM} \mathcal{M}_{\rm NP}^* +
    \mathcal{M}_{\rm NP} \mathcal{M}_{\rm SM}^*)  \\
    \propto & \frac{\hat s(\hat s-m_S^2)}{(\hat s-m_S^2)^2+m_S^2\Gamma_S^2}\sumall (\ANP (\ASM)^* + \ASM  \ANP^* ) + \frac{\hat s m_S \Gamma_S}{(\hat s-m_S^2)^2+m_S^2\Gamma_S^2}\sumall (i\ASM \ANP^*-i\ANP (\ASM)^*),  \nonumber
\end{align}
where the second term follows the standard Breit-Wigner distribution while the first term exhibits a peak-and-dip feature.
Because of the complex phase of the Breit-Wigner factor in Eq.~\eqref{eq:MnpFull}, both the real and imaginary parts of $\mathcal{A}_{\rm NP}$ can substantially interfere with the real SM amplitude when $\sqrt{\hat s}\sim m_S$.
The first term of Eq.~\eqref{eq:inteference_s_dependence} arises from the interference between $\mathcal{A}_{\rm SM}$ and $\re{\mathcal{A}_{\rm NP}}$ 
while the second term arises from the interference between $\mathcal{A}_{\rm SM}$ and $\im{\mathcal{A}_{\rm NP}}$.
The interference term contributes to  the total cross section as
\begin{eqnarray}
    \label{eq:inteference_s_dependence_explicit}
    \hat{\sigma}_{\rm INT} 
    &=& 
    \frac{\beta}{32\pi\hat s} \times a_{\rm INT}\times    \left(\frac{\hat{s}(\hat{s}-m_S^2)(\beta^2 c_t\re{c_g'} + \tilde c_t\re{\tilde{c}_g'} )}{ (\hat{s}-m_S^2)^2 + m_S^2\Gamma_S^2} +  \frac{\hat{s}m_S\Gamma_S(\beta^2 c_t \im{c_g'} + \tilde c_t \im{\tilde{c}_g'})}{ (\hat{s}-m_S^2)^2 + m_S^2\Gamma_S^2} \right)
\end{eqnarray}
where
\begin{equation}\label{eq:factor_aINT}
    a_{\rm INT}=\frac{  \sqrt{2} \alpha_s^2 \tanh^{-1}(\beta)}{\beta }\frac{vm_t}{\Lambda^2}.
\end{equation}

\begin{figure}
    \centering
    \includegraphics[width=0.45\linewidth]{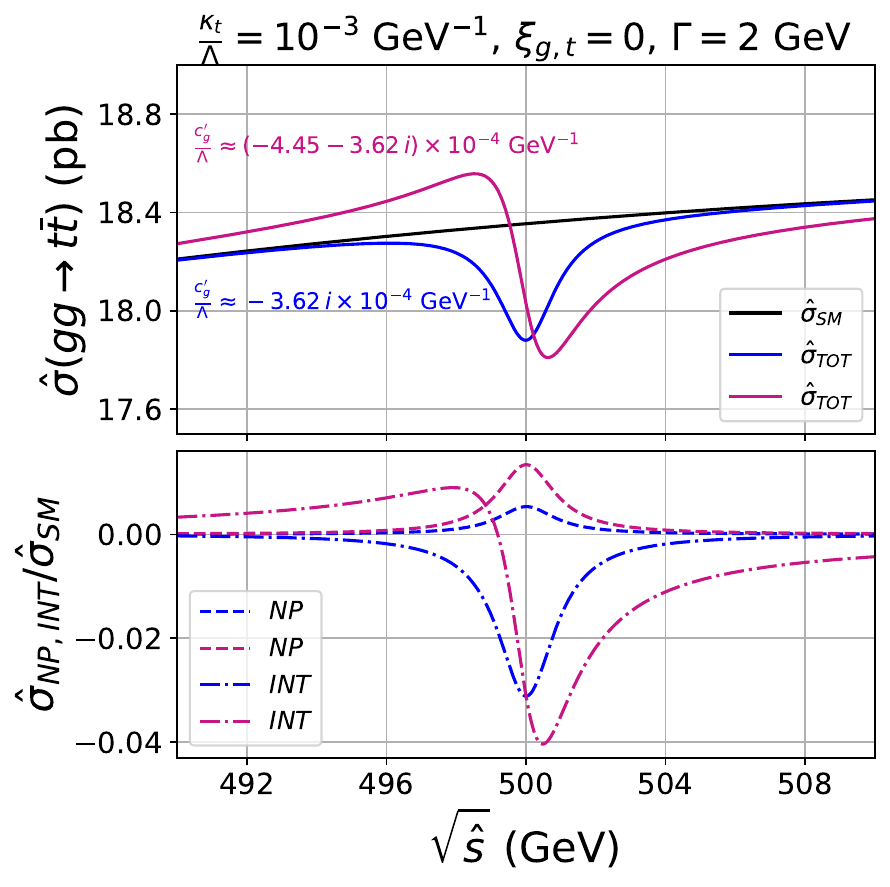}
    \caption{Parton level invariant mass distributions from the new-physics-squared term and interference terms for purely CP-even scalar $S$.   Upper: parton level $t\bar t$ production cross section as a function of $\sqrt{\hat{s}}$ for the SM (black line) and with the resonant $S$ (colored lines). Lower: the relative contribution of the new-physics-squared (dashed line) and interference effect (dashed dotted lines) with respect to SM process.
    The decay width is a manual input here for a better illustration. 
   }
    \label{fig:totalXS_illustration}
\end{figure}

Unlike the new-physics-squared contribution, which follows a Breit-Wigner distribution, the interference term leads to a more complicated resonance line shape, and the two terms with different energy dependence arise from the complex $Sgg$ vertices.
The peak-and-dip term depends on the real parts of the $Sgg$ vertices $c_g'$ and $\tilde{c}_g'$, which receive contributions from both the bare couplings in Eq.~\eqref{eq:Lagrangian} and the top quark loop.
The Breit-Wigner distribution term is related to the imaginary parts of the $Sgg$ vertices, and therefore only receives contribution from the top quark loop above threshold.
Then the coefficient of the Breit-Wigner distribution can be rewritten as
\begin{equation}
    \beta^2 c_t \im{c_g'} + \tilde{c}_t \im{\tilde{c}_g'}  =-  \frac{\kappa_t^2 v}{\sqrt{2}m_t} \left(\frac{\im{F}}{3}\beta^2\cos^2\xi_t + \frac{\im{\tilde F}}{2}\sin^2\xi_t \right) \, ,
\end{equation}
where $F$ and $\tilde{F}$ are loop functions defined in Eq.~\eqref{eq:loopfunctions} and their imaginary parts are always positive as shown in Fig.~\ref{fig:loop_functions}. Therefore, when integrating over the invariant mass window covering the resonance, the interference effect always has a negative contribution to the total cross section for any $\xi_t$.

We illustrate this energy dependence in Fig.~\ref{fig:totalXS_illustration} where we consider two example parameter choices for a CP-even scalar $S$.
In the magenta lines we take the $Sgg$ bare coupling to be zero, $c_g=0$, so that the scalar is only produced from top quark loop. The real part of the $Sgg$ vertex leads to the peak-and-dip distribution.
For the blue lines we take the bare coupling $c_g$ to exactly cancel the real part from the top quark loop contribution, leaving only the imaginary part of the $Sgg$ vertex and hence a pure dip with a Breit-Wigner shape. We also see that the interference term always has a negative contribution when integrating over the energy.

Figure~\ref{fig:totalXS_illustration} also shows that the interference contribution to the cross section can be larger in magnitude than the new-physics-squared contribution. This condition can be quantified by comparing the Breit-Wigner term of Eq.~\eqref{eq:inteference_s_dependence_explicit} and the new-physics-squared term, Eq.~\eqref{eq:NP_xs}.
The interference effect is comparable to or larger than the new-physics-squared when
\begin{equation}
\frac{\Gamma_S}{m_S} \gtrsim 
\frac{a_{\rm NP}}{a_{\rm INT}}
\frac{\left(\left|c_g^{\prime}\right|^2+\left|\tilde{c}_g^{\prime}\right|^2\right)\left(\beta^2 c_t^2+\tilde{c}_t^2\right)}{\left|\beta^2 c_t \im{c_g^{\prime}}+\tilde{c}_t \im{\tilde{c}_g^{\prime}}\right|} .
\end{equation}
Here the right-hand side scales as the square of the new physics couplings 
Since the decay width also depends on the coupling $c_{t/g}$, this condition can be rewritten in terms of branching ratios as
\begin{equation}\label{eq:BrggBrtt}
\mathrm{BR}(S\to gg) \mathrm{BR}(S\to t\bar t) \lesssim \frac{16  }{3} \frac{\left(\tanh ^{-1} \beta\right)^2}{\beta}\left(\frac{\alpha_s m_t}{m_S}\right)^2
\frac{\left(\beta^2 c_t \operatorname{Im} c_g^{\prime}+\tilde{c}_t \operatorname{Im} \tilde{c}_g^{\prime}\right)^2}{\left(\left|c_g^{\prime}\right|^2+\left|\tilde{c}_g^{\prime}\right|^2\right)\left(\beta^2 c_t^2+\tilde{c}_t^2\right)} ,
\end{equation}
where the right-hand side is generally of order 1\% and does not scale with the couplings.
We see that this condition holds when the branching fraction $S\to gg$ is small, which is usually satisfied as estimated after Eq.~\eqref{eq:decay_rates}.
Hence, the interference is sizable unless the bare couplings $c_g,\tilde{c}_g$ are large enough to enhance ${\rm BR}(S\to gg)$.

\subsection{CP-Violating Observables -- New-Physics-Squared}

Similarly to the total cross section, CP-violating observables receive contributions from both the new-physics-squared term and the interference term.
We start with the new-physics-squared term. The most studied CP-violating spin observables in  scalar decays is the azimuthal angle asymmetry~\cite{Ackerschott:2023nax, Goncalves:2018agy}. 
\begin{eqnarray}
    \epsilon_{\Delta \phi} &=& \frac{N(\Delta\phi > 0 ) - N(\Delta\phi < 0)}{N(\Delta\phi > 0 ) + N(\Delta\phi < 0)} \, ,
\end{eqnarray}
where $\Delta\phi$ is azimuthal angle difference between the decay product of $t$ and $\bar t$, also can be defined by the triple product in the $t\bar{t}$ rest frame,
\begin{eqnarray}
    \Delta\phi &=& \text{sign}(\vec{p_t}\cdot(\vec{p}_{\bar X}\times\vec{p}_{X})) \arccos\left(\frac{\vec{p}_t \times \vec{p}_X}{|\vec{p}_t \times \vec{p}_X|}\cdot\frac{\vec{p}_t \times \vec{p}_{\bar X}}{|\vec{p}_t \times \vec{p}_{\bar X}|} \right) \, ,
\end{eqnarray}
with $X$ and $\bar X$ the decay product of $t$ and $\bar t$, respectively.

The azimuthal angle difference $\Delta\phi$ transforms as $\Delta\phi\to -\Delta\phi$ under CP conjugation. Therefore, the azimuthal angle asymmetry, $\epsilon_{\Delta\phi}$, is a direct CP-violating observable. In terms of the spin density matrix in Eq.~\eqref{eq:DensitymatrixCij}, the $\Delta\phi$ distribution, in the di-lepton decay mode ($X=\ell^+$ and $\bar X=\ell^-$) as an example, is given by~\cite{Baumgart:2012ay} 
\begin{eqnarray}\label{eq:azimuthalAsymmetry}
    \frac{1}{\hat \sigma}\frac{d \hat \sigma}{d\Delta\phi} &=& \frac{1}{2\pi}\left( 1 - \frac{\pi^2}{16}\left(\frac{C_{11}+C_{22}}{2A}\cos\Delta\phi + \frac{C_{21} - C_{12}}{2A}\sin\Delta\phi \right)\right).
\end{eqnarray}
Since the azimuthal asymmetry is given by the anti-symmetric part of the spin correlation matrix $C_{12}^-\equiv C_{12}-C_{21}$ after normalization $\epsilon_{\Delta\phi}=\pi C_{12}^-/(16A)$~\cite{Bernreuther:2015yna}, in the following we also refer to $C_{12}^-$ as azimuthal asymmetry.

The SM process does not contribute to the anti-symmetric part of the correlation matrix, so the unnormalized $C_{12}^-$ can be written as
\begin{equation}
    C_{12}^-  = (C_{12}^-)_{\rm NP} + 
    (C_{12}^-)_{\rm INT} .
\end{equation}
The new-physics-squared contribution is
\begin{eqnarray}\label{eq:C12_np2}
    (\bar C_{12}^-)_{\rm NP} &=& -  2 a_{\rm NP} \frac{\hat{s}^2}{ (\hat{s}-m_S^2)^2 + m_S^2 \Gamma_S^2 }  (|c_g'|^2 + |\tilde{c_g}'|^2) \kappa_t^2 \beta \sin2\xi_t,
\end{eqnarray}
which is directly related to the CP-phase $\xi_t$ in the Yukawa coupling of the heavy scalar $S$.

\subsection{CP-Violating Observables -- Interference}

At the amplitude level, all the CP-violating effects arise from the interference between the CP-even and CP-odd final states, i.e., $\Psi^+_{t\bar t}$ and $\Psi^-_{t\bar t}$ in different rows of Table~\ref{tab:amplitudes}.
On the one hand, the scalar $S$ can mediate both CP-conserving and violating interactions in top pair production, and their interference effect leads to the CP-violating observables of the new-physics-squared term in Eq.~\eqref{eq:C12_np2}. On the other hand, the CP-violating new physics amplitude can also interfere with the CP-conserving SM amplitudes, which leads to additional CP-violating effects.

Before explicitly calculating the CP-observables, by looking at the interference effect at the amplitude level, we can first note two major differences between the CP-violating effect from new-physics-squared and the signal-background interference.

First, the interference effect leads to additional CP-violating observables.
Without considering the interference with the SM amplitude, the top pair produced through $c_t\bar t t S$ and $i\tilde{c}_t \bar t\gamma_5t S$ couplings is in the spin state of
\begin{equation}\label{eq:state2}
    \mathcal{M}_{\rm NP} \quad \to \quad c_t\Psi^+ - \tilde c_t i \Psi^- =\frac{1}{\sqrt{2}} (e^{-i\xi_t} \ket{++} + e^{i\xi_t} \ket{--})
\end{equation}
when $\beta=1$.
Here, both $\Psi^+$ and $\Psi^-$ are produced from the new physics amplitude in Table~\ref{tab:amplitudes} so their relative phase are fixed. The non-zero CP phase $\xi_t$ gives rise to the asymmetry in azimuthal rotation and the asymmetry in Eq.~\eqref{eq:azimuthalAsymmetry}.  Note that here there is no net polarization of the top quark because different helicities have the same production probability. 
In terms of signal-background interference, with one of $\Psi^\pm$ comes from the new physics amplitude while the other comes from the SM amplitude, the relative phase between $\Psi^+$ and $\Psi^-$ can change due to the propagator. 
For example, the SM and resonance contributions will gain an additional $\pi/2$ phase between $\Psi^+$ and $i\Psi^-$ from the propagator at $\hat s=m_S^2$. To gain an intuition of the impact of this relative phase, we schematically write the amplitude as (neglecting coupling and other factors) 
\begin{equation}\label{eq:state1}
  \mathcal{M}_{\rm NP}+\mathcal{M}_{\rm SM} \quad\to\quad \Psi^+ + \Psi^- = \ket{++},
\end{equation}
where the top quark always has positive spin while the anti-top always has negative spin (positive helicity). In this case the spin correlation between $t$ and $\bar t$ vanishes, and the CP-violating observable is instead the net polarization asymmetry
\begin{equation}
B^{-}_i\equiv B^t_i-B^{\bar t}_i.
\end{equation}

Second, the new-physics-squared term and the interference effect are sensitive to different CP-violating couplings.
The new-physics-squared term is sensitive to the CP-phase in the $St\bar t$ coupling but does not directly depend on the CP-violating $Sgg$ couplings. The signal-background interference, however, can probe the CP phases in both the quark sector and the gluon sector. 
As shown in Table~\ref{tab:amplitudes}, the CP-violating interference between signal and background involves $\tilde c_g'$ while the CP violation from new-physics-squared only involves $|\tilde c_g'|^2$.

The CP-violating observables from interference effects can also be calculated from the spin density matrix.
Similar to Eq.~\eqref{eq:inteference_s_dependence} but without tracing over final state spin, the energy dependence of the interference term around $m_S$ is given by
\begin{align}
    \label{eq:inteference_s_dependence_Rmatrix}
    R_{\rm INT} &= \overline{\sum}  (\mathcal{M}_{\rm SM} \mathcal{M}_{\rm NP}^\dagger +
    \mathcal{M}_{\rm NP} \mathcal{M}_{\rm SM}^\dagger)  \\
    &\propto \frac{\hat{s}(\hat{s}-m_S^2)}{(\hat{s}-m_S^2)^2+m_S^2\Gamma_S^2} \overline{\sum}(\ANP (\ASM)^\dagger+\ASM \ANP^\dagger ) + \frac{\hat{s} m_S \Gamma_S}{(\hat{s}-m_S^2)^2+m_S^2\Gamma_S^2} \overline{\sum}(i\ASM \ANP^\dagger-i\ANP (\ASM)^\dagger ) .\nonumber
\end{align}
The unnormalized $C_{ij}^-$ and $B_i$  depend linearly on the interference part of the production density matrix, and can be calculated directly from the decomposition in Eq.~\eqref{eq:DensitymatrixCij} as
\begin{equation}
    (C_{ij})_{\rm INT} = \tr(\sigma_i\otimes \sigma_j R_{\rm INT}), \qquad B_i^{t}= \tr(\sigma_i\otimes I_2 R_{\rm INT}), \qquad B_i^{\bar t}= \tr(I_2\otimes \sigma_i R_{\rm INT}).
\end{equation}
As with the interference contribution to the total cross section in  Eq.~\eqref{eq:inteference_s_dependence_explicit},
both the polarization asymmetry and the azimuthal asymmetry from the interference effects have the following energy dependence after integrating over scattering angle: 
\begin{eqnarray}\label{eq:cdiff}
    (\bar C_{12}^-)_{\rm INT} &=& -2\beta a_{\rm INT} \left[\frac{ \hat{s}(\hat{s}-m_S^2)}{(\hat{s}-m_S^2)^2 + m_S^2\Gamma_S^2}(\tilde{c}_t\re{c_g'} + c_t\re{\tilde{c}_g'}  ) + \frac{\hat{s}m_S\Gamma_S}{(\hat{s}-m_S^2)^2 + m_S^2\Gamma_S^2} (\tilde{c}_t\im{c_g'} + c_t\im{\tilde{c}_g'} )\right],\qquad\\
\label{eq:bdiff}
    \bar B_{3}^{-} &=& -2\beta a_{\rm INT}\left[ \frac{\hat{s}(\hat{s}-m_S^2)}{(\hat{s}-m_S^2)^2 + m_S^2\Gamma_S^2}( c_t\im{\tilde{c}_g'}-\tilde{c}_t\im{c_g'} ) + \frac{\hat{s}m_S\Gamma_S}{(\hat{s}-m_S^2)^2 + m_S^2\Gamma_S^2}(\tilde{c}_t\re{c_g'} - c_t\re{\tilde{c}_g'}) \right].  \qquad
\end{eqnarray}
We see the complementarity of two CP-violating observables in different energy distributions.
In the first term of Eq.~\eqref{eq:inteference_s_dependence_Rmatrix}, the real parts of $c_g'(\tilde{c}_g')$ contribute to the azimuthal asymmetry while their imaginary parts contribute to the net polarization.
In the second term of Eq.~\eqref{eq:inteference_s_dependence_Rmatrix}, the real parts of $c_g'(\tilde{c}_g')$ contribute to the net polarization while their imaginary parts contribute to the azimuthal asymmetry.

\section{Experimental constraints and future prospects}
\label{sec:exp}

As a result of the energy dependence of the total cross section and the CP-violating observables, the experimental sensitivity to the scalar resonance depends on the binning in the $t\bar t$ invariant mass.
In this work, we consider the scenario where the experimental invariant mass bin is wider than the scalar decay width and covers the resonant threshold $m_S$.
In this case the peak-and-dip terms in Eqs.~\eqref{eq:inteference_s_dependence} and \eqref{eq:inteference_s_dependence_Rmatrix} integrate to approximately zero over the invariant mass bin.

In the following, we compute the hadron-level quantities, namely the $pp\rightarrow t \bar t$ cross section $\sigma$, and the corresponding $C_{12}^-$ and $B^-_3$, 
convoluting the parton distribution functions (PDFs) with NNPDF23\_nlo~\cite{Ball:2012cx} and $\sqrt{s}=13~{\rm TeV}$.
Here, for a more transparent comparison of the interference effect and new-physics-squared terms, we first lay out the narrow width approximation by replacing $\left((\hat s-m_S^2)^2+m_S^2\Gamma_S^2\right)^{-1}$ by $\pi \delta(\hat s-m_S^2)/(\Gamma_Sm_S)$ 
\begin{align}
\label{eq:totalXS_NWA}
\sigma &= \frac{\beta\tau}{32 m_S^2}\Big[a_{\rm NP}\frac{m_S}{\Gamma_S}(|c_g'|^2+|\tilde c_g'|^2)(\beta^2c_t^2+\tilde c_t^2) + a_{\rm INT}(\beta^2c_t\im{c_g'}+\tilde c_t\im{\tilde c_g'})\Big] \frac{dL}{d\tau},\\
\label{eq:C12_NWA}
\bar C_{12}^- &= -2\pi\beta \tau\Big[a_{\rm NP}\frac{m_S}{\Gamma_S}(|c_g'|^2+|\tilde c_g'|^2) \kappa_t^2 \sin2\xi_t + a_{\rm INT}(\tilde c_t\im{c_g'}+c_t\im{\tilde c_g'})\Big] \frac{dL}{d\tau},\\
\label{eq:deltaB_NWA}
\bar B^-_3 &= 2\pi\beta \tau a_{\rm INT}(c_t\re{\tilde c_g'}-\tilde c_t\re{c_g'}) \frac{dL}{d\tau},
\end{align}
where $\tau=\hat{s}/s$ and $dL/d\tau$ is the gluon-gluon parton luminosity at $\sqrt{\hat s}=m_S$.
For $\sigma$ and $C_{12}^-$, their first terms originate from the new-physics-squared contribution, while their second terms come from the interference contribution, and the common dimensionless factors are defined in Eq.~\eqref{eq:factor_aNP} and Eq.~\eqref{eq:factor_aINT}.
After integrating over the resonance, the peak-and-dip terms vanish, and the interference effect only contributes to the total cross section and to $C_{12}^-$ through the imaginary parts of $c_g'$ and $\tilde{c}_g'$, via the top quark loop, whereas the polarization asymmetry $B^-$ receives the interference contribution from the real parts of $c_g'$ and $\tilde{c}_g'$.

The interference contribution to $C_{12}^-$  depends only on the top quark loop, so it can be rewritten in terms of the $St\bar t$ CP phase as
\begin{equation}\label{eq:C12int_NWA}
    c_t \im{\tilde c_g'} + \tilde{c}_t \im{ c_g'}  =-  \frac{\kappa_t^2 v}{2\sqrt{2}m_t} \left(\frac{\im{F}}{3}+\frac{\im{\tilde F}}{2} \right) \sin 2\xi_t.
\end{equation}
Together with the new-physics-squared term in Eq.~\eqref{eq:C12_NWA}, we see that the azimuthal angle asymmetry, either from the new-physics-squared term or the interference effect, vanishes when there is no CP violation in the quark sector ($\xi_t=0,\pi/2, \pi, 3\pi/2$).
We also see that the interference and new-physics-squared term contribute to $C^{-}_{12}$ with opposite signs.
The polarization asymmetry, however, can be non-zero even when $\xi_t=0$ and shows sensitivity to $\xi_g$:
\begin{equation}\label{eq:DeltaB_decompose_xit_xig}
    c_t\re{\tilde c_g'}-\tilde c_t\re{c_g'} = 
    \kappa_t\kappa_g\sin(\xi_g-\xi_t)+
    \frac{\kappa_t^2 v}{2\sqrt{2}m_t} \left(\frac{\re{F}}{3}-\frac{\re{\tilde{F}}}{2}\right) \sin 2\xi_t \, ,
\end{equation}
and we see the complementarity of the two CP-violating observables.
It is also worth mentioning that typically the $\sin(\xi_g-\xi_t)$ term in Eq.~\eqref{eq:DeltaB_decompose_xit_xig} is more important: numerically $-0.2 \lesssim \re{F}/3- \re{\tilde F}/2\lesssim0.1$ for $400~\text{GeV} \leq m_S\leq1000~\text{GeV}$, so the $\sin(\xi_g-\xi_t)$ term is about one order of magnitude larger than the $\sin 2\xi_t$ term when $\kappa_t\sim\kappa_g$.

\subsection{Sensitivities to Benchmark Scenarios}

\begin{table}[h]
    \centering
    \begin{tabular}{|c|c|c|c|c|}
         \hline
         &  $\kappa_t/\Lambda~[{\rm TeV}^{-1}]$ & $\kappa_g/\Lambda~[{\rm TeV}^{-1}]$ & $m_S$ $[{\rm GeV}]$ & invariant mass window ${\rm GeV}$\\
         \hline
         Benchmark 1 & $2$ & $1$ & 500 & $490 <m_{tt}<510$ \\
         \hline
         Benchmark 2 & $ 1.5 $ & $1.8$ & 500 & $490<m_{tt}<510$ \\
         \hline
         Benchmark 3 & $[0.5,4]$ & 0 & 500 & $490<m_{tt}<510$ \\
         \hline
    \end{tabular}
    \caption{Benchmark parameter choices.}
    \label{tab:benchmark}
\end{table}

We consider the three benchmark parameter choices listed in Table~\ref{tab:benchmark} to show how different CP-violating observables probe the CP phases $\xi_t$ and $\xi_g$.
In the first two benchmark choices, we fix the overall coupling strengths $\kappa_{t/g}$ and vary the CP phases $\xi_{t/g}$. As discussed in Eq.~\eqref{eq:BrggBrtt}, the interference effect is usually more important than the new-physics-squared contribution unless the bare couplings $c_g$ and $\tilde{c}_g$ are large. The first two benchmark parameter choices represent two qualitatively distinct regimes, 
with the interference term sizeable in the the first benchmark and the new-physics-squared term dominating in the second.
In the third benchmark choice we consider the scenario in which the dimension-5 $Sgg$ bare coupling is negligible, and probe only $St\bar t$ coupling and its CP phase. 

The two CP-violating observables correspond to specific entries of the spin quantum state of $t\bar t$. Therefore, the experimental constraint on CP violation can be directly achieved with the quantum tomography of the $t \bar t$ system~\cite{Lamba:2026jfm,Lamba:2026sni,Perelstein:2026dbu,Erdogan:2026cbe}.
To set the experimental constraints on the heavy scalar $S$, we assume the measurements agree with the SM predictions and define the following $\chi^2$ 
\begin{align}
    \chi^2_{C_{ij}}(\xi_t, \xi_g) &= \left(\frac{\hat C_{ij,\rm SM} - \hat C_{ij}(\xi_t,\xi_g)}{\Delta \hat C_{ij,\rm exp}}\right)^2 + 1, \\
    \chi^2_B(\xi_t, \xi_g) &= \left(\frac{ \hat B_{3,\rm SM}^- - \hat B^-_3(\xi_t,\xi_g) }{\Delta B^-_{3,\rm exp}} \right)^2+1, \\
    \chi^2_{\sigma}(\xi_t, \xi_g) &= \left( \frac{\sigma_{\rm SM} - \sigma(\xi_t,\xi_g))}{\Delta \sigma} \right)^2 + 1,
\end{align}
where the ``+1" accounts for fluctuations in measurements from the SM predictions~\cite{Korshynska:2024suh}, $\hat{C}_{ij}$ and $\hat B_i$ are the normalized correlation matrix and polarization vector, integrated in the invariant mass bin we consider,
\begin{equation}\label{eq:NormalizedCij}
    \hat{C}_{ij} = \frac{ \int \bar C_{ij} \frac{d\mathcal{L}}{d\tau} ds}{ \int \bar A \frac{d\mathcal{L}}{d\tau} ds},
\end{equation}
and likewise for $\hat{B}_i$.
When calculating the $\chi^2$, the SM value and new physics predictions are both calculated at the leading order. We assume that the high-order correction can be approximated by a scaling factor so that the relative uncertainty reported from the experiment can be applied to the constraint. At the leading order, $C^-_{ij,\rm SM}= B_{i, \rm SM}^-=0$.

\begin{table}[h]
    \centering
    \begin{tabular}{|c|c|c|c|c|c|c|}
         \hline
         &  $\Delta\hat{C}^-_{12,\rm exp}$ & $\Delta\hat{C}_{11,\rm exp}$ & $\Delta\hat{C}_{22,\rm exp}$ & $\Delta\hat{C}_{33,\rm exp}$  & $\Delta\hat{B}^-_{3,\rm exp}$ & $\Delta\sigma/\sigma_{\rm SM}$ \\
         \hline
         $400<m_{tt}<600$~\cite{CMS:2024zkc} & $0.021$ & 0.02 & 0.013 & 0.025 & $0.011$ & - \\
         \hline
         $490<m_{tt}<510$ & $ 0.067 $ & 0.064 & 0.042 & 0.080 & $0.036$  & 0.02 \\
         \hline
         $490<m_{tt}<510$, HL-LHC projection & $0.014$ & 0.013  & 0.009 & 0.017 & 0.008  & 0.01 \\
         \hline
    \end{tabular}
    \caption{Uncertainty rescalings for the smaller invariant mass bin relative to the Run-2 CMS analysis~\cite{CMS:2024zkc}  and for the HL-LHC projections. For the cross section, we consider the scenario where the systematic uncertainty is expected to be reduced by a factor of 2 at the HL-LHC~\cite{CMS-NOTE-2025-003}.}
    \label{tab:uncertainties}
\end{table}

The experimental errors on $\hat C_{ij}$ and $\hat B_i$ are reported to be dominated by statistical uncertainty. Since we will choose a different invariant mass window than reported by Ref.~\cite{CMS:2024zkc}, we take the experimental uncertainties of $\hat C_{ij}$ and $\hat B_i^{t}/\hat B^{\bar t}_i$ reported in the invariant mass window $400$~GeV$<m_{tt}<600$~GeV with $\sqrt{s}=13~{\rm TeV}$ and rescale it according to the number of events in a smaller invariant mass bin in Table~\ref{tab:uncertainties}.
For completeness, we also include the CP-conserving spin correlations $\hat{C}_{11}$, $\hat{C}_{22}$ and $\hat C_{33}$ in the fit, and their analytical expression are listed in Appendix~\ref{app:otherCij}. All the other spin observables are zero for both the SM and our model at the leading order.
On the other hand, the uncertainty of the total cross section of $t\bar t$ production is dominated by systematic uncertainty, which does not scale with a smaller invariant mass window.
We take $\Delta \sigma/\sigma_{\rm SM} = 2\%$ as reported in Ref.~\cite{CMS:2024ybg} for the bin of $470{~\rm GeV}<m_{t\bar t}< 620{~\rm GeV}$.

\begin{figure}[]
    \subfigure[]{\includegraphics[scale=0.45]{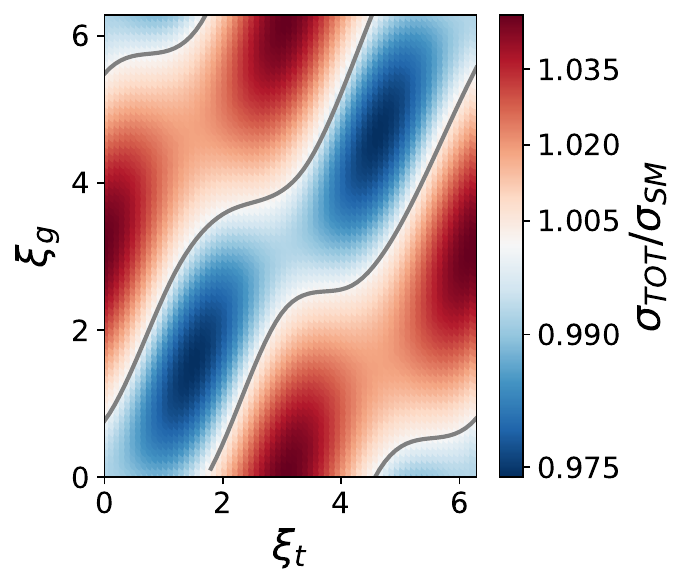}}
    \subfigure[]{\includegraphics[scale=0.45]{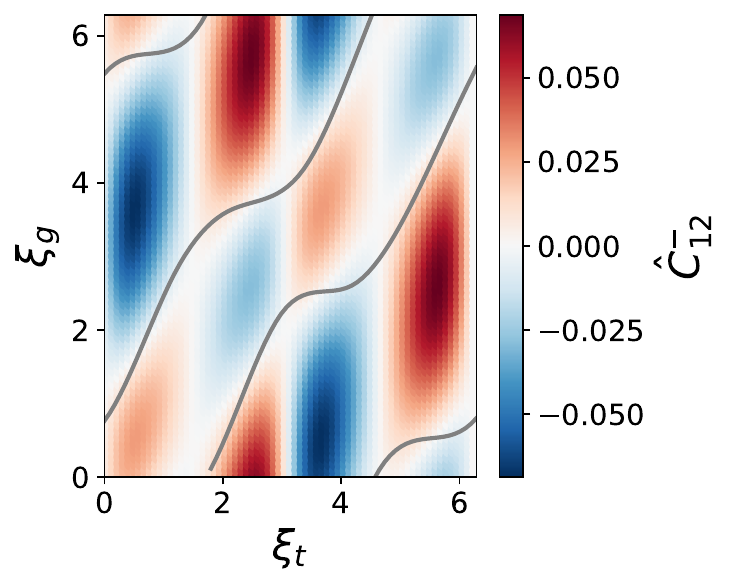}}
    \subfigure[]{\includegraphics[scale=0.45]{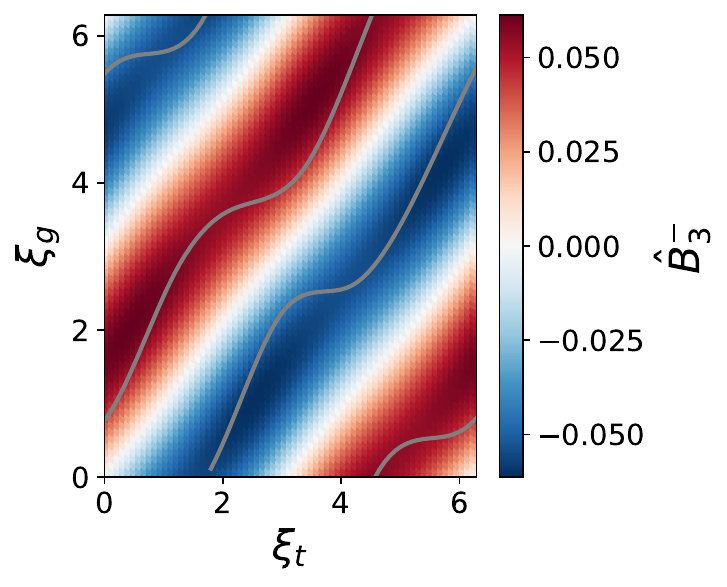}}
    \caption{ Total cross section and CP-violating spin observables $\hat C_{12}^-$ and $\hat B_3^-$ as functions of the CP phases $(\xi_t,\xi_g)$ for Benchmark 1. The grey lines correspond to ``nothingness" in the total cross section.
    }
\label{fig:XS_C_B_benchmark1}
\end{figure}

\begin{figure}[]
    \subfigure[]{\includegraphics[width=0.3\textwidth,clip]{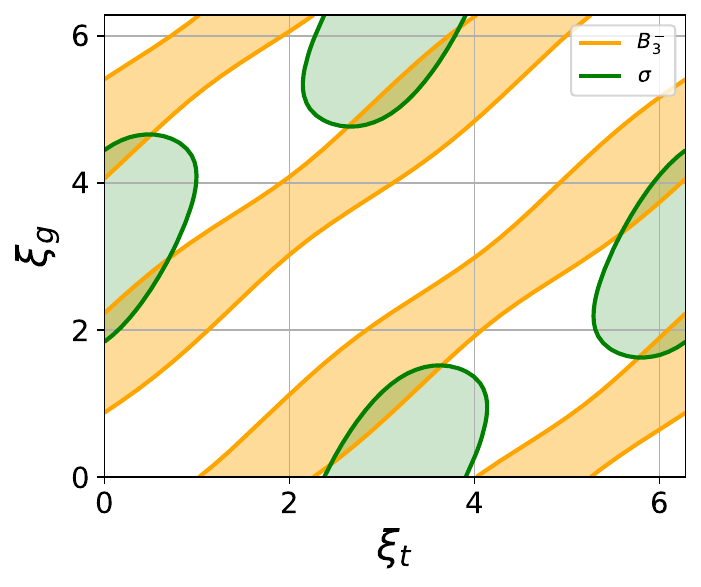}}
    \subfigure[]{\includegraphics[width=0.3\textwidth,clip]{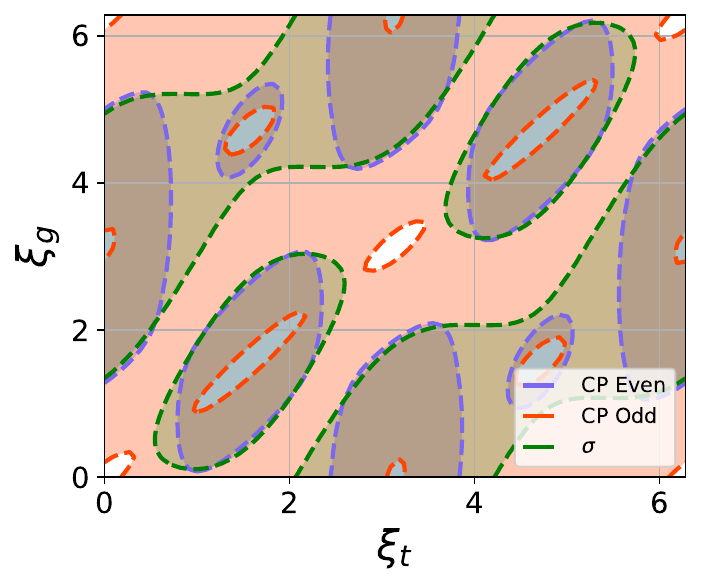}}
    \subfigure[]{\includegraphics[width=0.3\textwidth,clip]{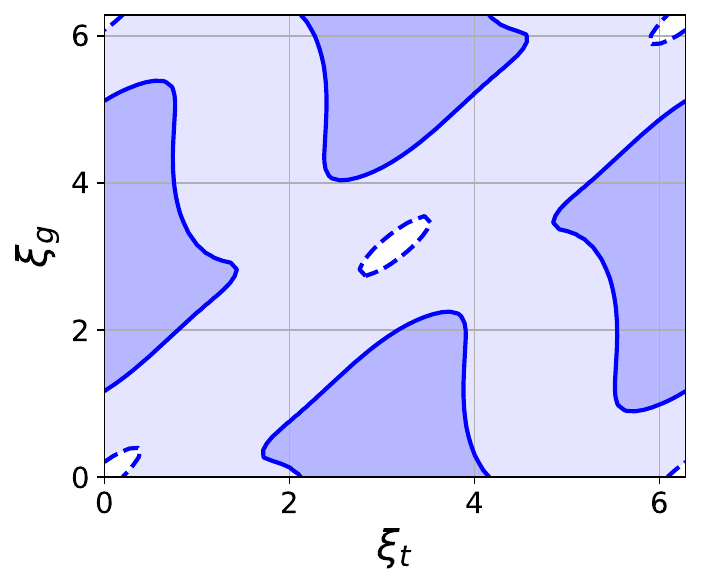}}
    \caption{Sensitivity estimates for Benchmark 1. (a) Excluded (shaded) region at 90~\% confidence level (CL) from each observable based on the Run-2 CMS analysis~\cite{CMS:2024zkc}. 
    (b) HL-LHC sensitivity projections for the total cross section, CP-even, and CP-odd spin observables at 90~\% CL.
    (c) Combined result for the total cross section, CP-even, and CP-odd spin observables at 90~\% CL for Run-2 (solid line/dark blue region) and HL-LHC (dashed line/light blue region).} 
\label{fig:sensitivity_benchmark1}
\end{figure}

The integrated cross section and two CP-violating observables for Benchmark 1 are shown in Fig.~\ref{fig:XS_C_B_benchmark1} as a function of two CP phases.
As discussed above, the interference effect in the first benchmark scenario can be large enough to cancel the contribution of the new-physics-squared term. Then the total cross section can be smaller than the SM prediction, as shown in Fig.~\ref{fig:XS_C_B_benchmark1}(a) where the new scalar has an overall positive/negative contribution to the total cross section in the red/blue region, and the gray line shows the ``nothingness" boundary.
Figure~\ref{fig:XS_C_B_benchmark1}(b) shows the azimuthal asymmetry, and we see that it primarily depends on $\xi_t$ and vanishes when $\xi_t=0,\pi/2, \pi$, or $3\pi/2$.
As discussed above in Eq.~\eqref{eq:C12_NWA} and Eq.~\eqref{eq:C12int_NWA}, the $C_{12}^-$ from the new-physics-squared term approximately follows the $-\sin2\xi_t$ distribution while the interference contribution follows the $\sin2\xi_t$ distribution. 
In the region where the total cross section is smaller than SM, we see clearly that the $C_{12}^-$ is also dominated by interference contribution and follows the $\sin 2\xi_t$ distribution. 
The other CP-violating observable, $B^-_3$, depends on both $\xi_g$ and $\xi_t$ and approximately follows a $\sin(\xi_g-\xi_t)$ distribution. 
As seen in Fig.~\ref{fig:XS_C_B_benchmark1}(c), the larger deviations in $B_3^-$ occur near nothingness. Hence, $B_3^-$ provides a complementary observable in  a resonance search for Benchmark 1.
The experimental constraints from individual observables are shown in Fig.~\ref{fig:sensitivity_benchmark1}(a), where the shaded region denotes the currently excluded parameter space at 90\% CL.
Although the polarization asymmetry $B_3^-$ and the azimuthal asymmetry $C_{12}^-$ are of the same order of magnitude ($\sim 5\%$) in Fig.~\ref{fig:XS_C_B_benchmark1}, we find that $B_3^-$ provides a better sensitivity to new physics than $C_{12}^-$, which cannot probe this benchmark choice at 90\% C.L with current data. This is because experimentally the spin of a single top quark is measured to a better precision than the spin correlation between top quark pairs~\cite{CMS:2024zkc}.
Fig.~\ref{fig:sensitivity_benchmark1}(a) also shows clearly the CP-violating observables can significantly enhance the sensitivity of scalar resonant searches especially when the interference effect is sizeable.
When considering future projections with the statistics of the HL-LHC, the spin correlation observables also probe the parameter space as shown in Fig.~\ref{fig:sensitivity_benchmark1}(b), where the red region is constrained from the combination of CP-violating spin observables $(B_3^-,C_{12}^-)$, the purple region is constrained from the combination of CP-conserving spin observables $(C_{11},C_{22},C_{33})$, and the green region is from the cross section.  
We see the complementarity between different observables and the combined plots in Fig.~\ref{fig:sensitivity_benchmark1}(c) shows that the CP-violating spin observables provide the strongest probe of the parameter space. Finally, it is worth remarking that, as expected, the CP-odd observables (Fig.~\ref{fig:sensitivity_benchmark1}(b)) do not constrain the case of a  pure scalar ($\xi_t,\ \xi_g\in\{0,\pi\}$) or pure pseudoscalar ($\xi_t,\ \xi_g\in\{\pi/2,\ 3\pi/2\}$).

\begin{figure}[]
    \subfigure[]{\includegraphics[scale=0.45]{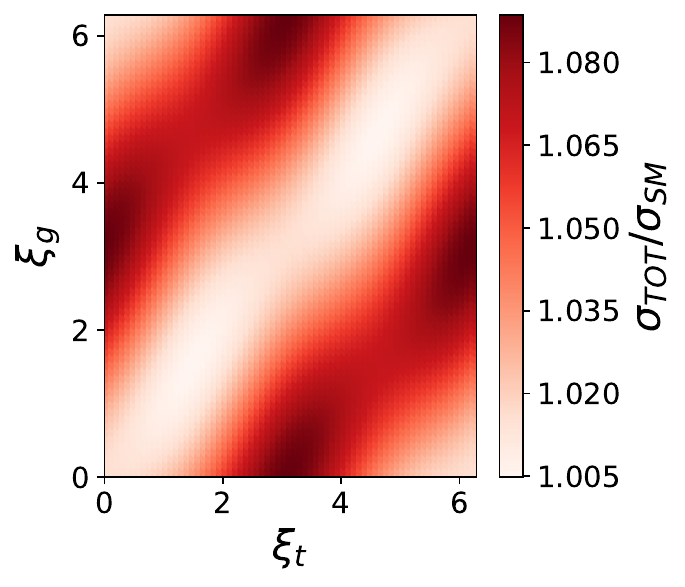}}
    \subfigure[]{\includegraphics[scale=0.45]{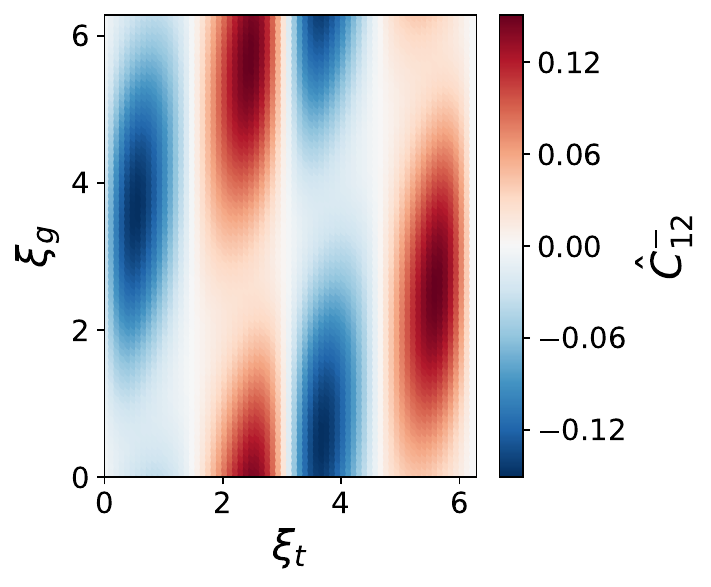}}
    \subfigure[]{\includegraphics[scale=0.45]{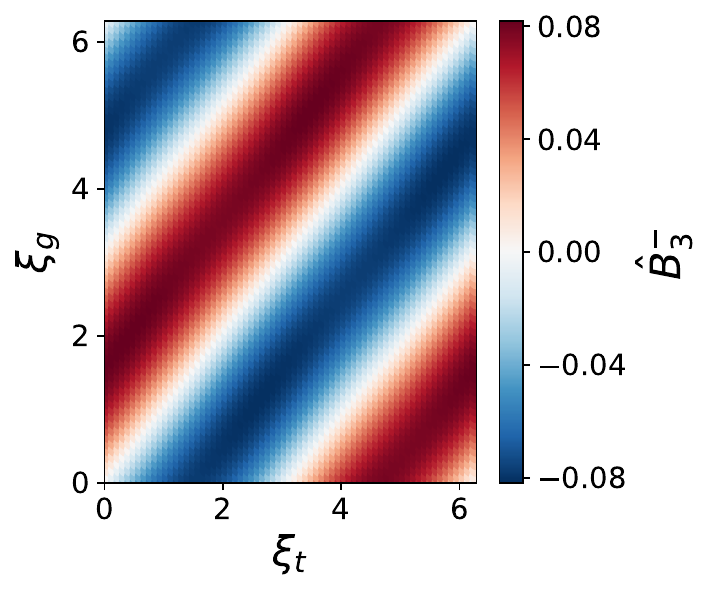}}
    \caption{ Same as Fig.~\ref{fig:XS_C_B_benchmark1}, but for Benchmark 2. Here the cross section is now always larger than the SM value.  }
\label{fig:XS_C_B_benchmark2}
\end{figure}

\begin{figure}[]
    \subfigure[]{\includegraphics[width=0.3\textwidth,clip]{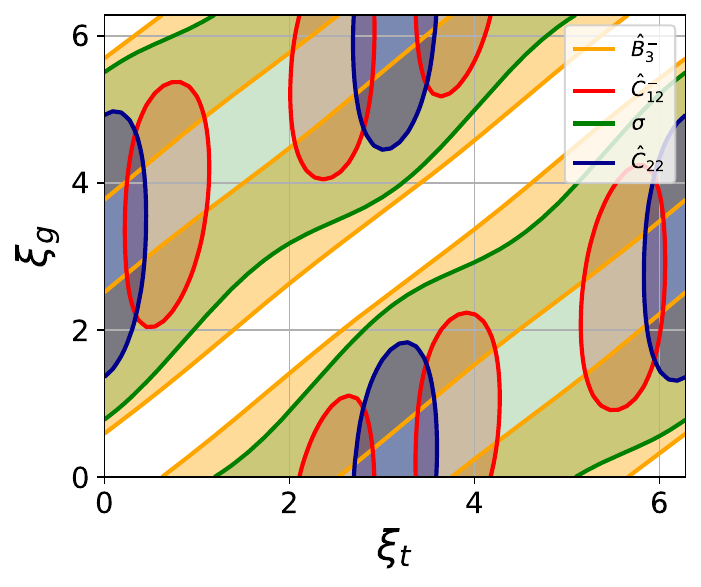}}
    \subfigure[]{\includegraphics[width=0.3\textwidth,clip]{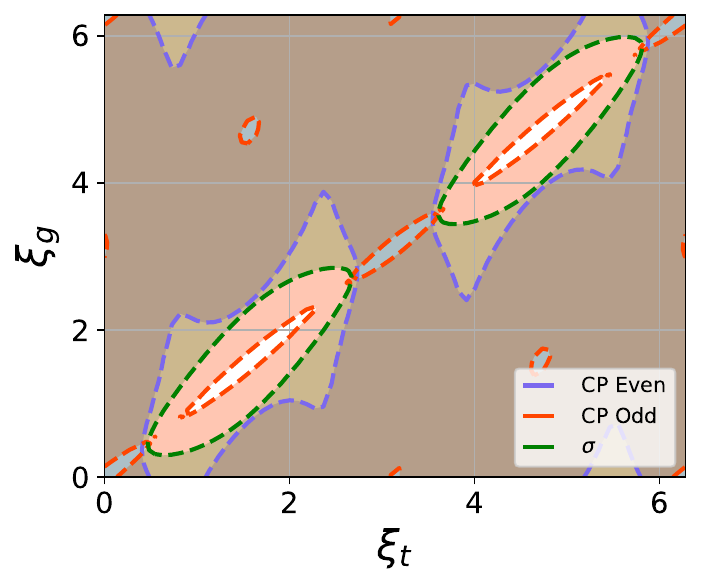}}
    \subfigure[]{\includegraphics[width=0.3\textwidth,clip]{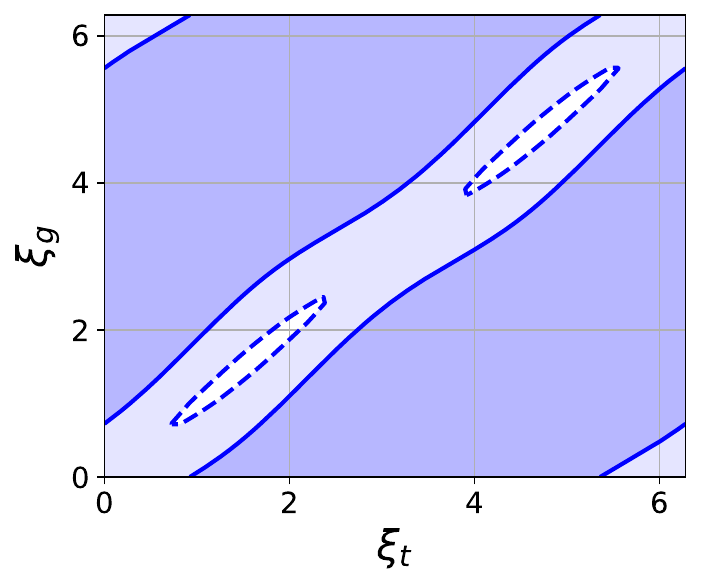}}
    \caption{ Sensitivity estimates for Benchmark 2.   
    (a) Excluded (shaded) region at 90~\% CL from each observable based on the Run-2 CMS analysis~\cite{CMS:2024zkc}. 
    (b) HL-LHC sensitivity projections for the total cross section, CP-even, and CP-odd spin observables at 90~\% CL.
    (c) Combined result for the total cross section, CP-even, and CP-odd spin observables at 90~\% CL for Run-2 (solid line/dark blue region) and HL-LHC (dashed line/light blue region).
    }
\label{fig:sensitivity_benchmark2}
\end{figure}

In the second benchmark the production rate is larger so that the new-physics-squared terms become more important.
As shown in Fig.~\ref{fig:XS_C_B_benchmark2}(a), the heavy scalar always has positive contributions to the total cross section because the new-physics-squared term is larger than the interference terms.
In this case the total cross section also provides a stronger constraint as shown in the green region in Fig.~\ref{fig:sensitivity_benchmark2}(a).
The azimuthal asymmetry mainly depends on $\xi_t$, following the $-\sin 2\xi_t$ distribution from new-physics-squared term as shown in Fig.~\ref{fig:XS_C_B_benchmark2}(b). The additional structures arise from the cancellation between new-physics-squared terms and interference terms.
Unlike Benchmark 1, where both $\sigma$ and $C_{12}^-$ can be dominated by the interference effect, in Benchmark 2 the new-physics-squared term always dominates for both $\sigma$ and $C_{12}^-$. 
Since the polarization asymmetry arises only from the interference effect, in this parameter choice, typically  $\hat B_3^-$ is slightly smaller than $\hat C_{12}^-$.
However, the polarization asymmetry can still probe some parameter space beyond the reach of the total cross section.
Figure~\ref{fig:sensitivity_benchmark2}(b) and (c) show the projected HL-LHC constraints from CP-conserving/violating observables and their combinations, similar to the first benchmark choice. As we can see from the comparison, when the new-physics-squared contribution dominates, the spin observables probe less additional parameter space than the total cross section. Nevertheless, the CP odd observables provide the dominant constraints at the HL-LHC.

\begin{figure}[]
    \subfigure[]{\includegraphics[scale=0.45]{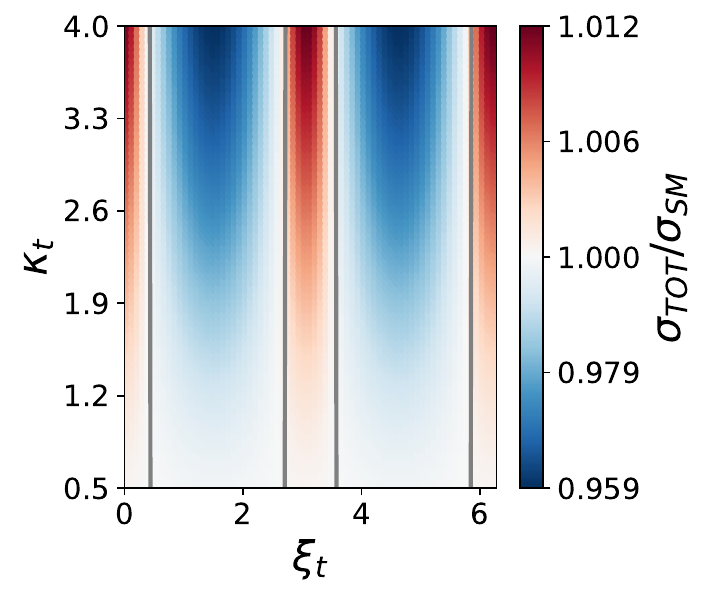}}
    \subfigure[]{\includegraphics[scale=0.45]{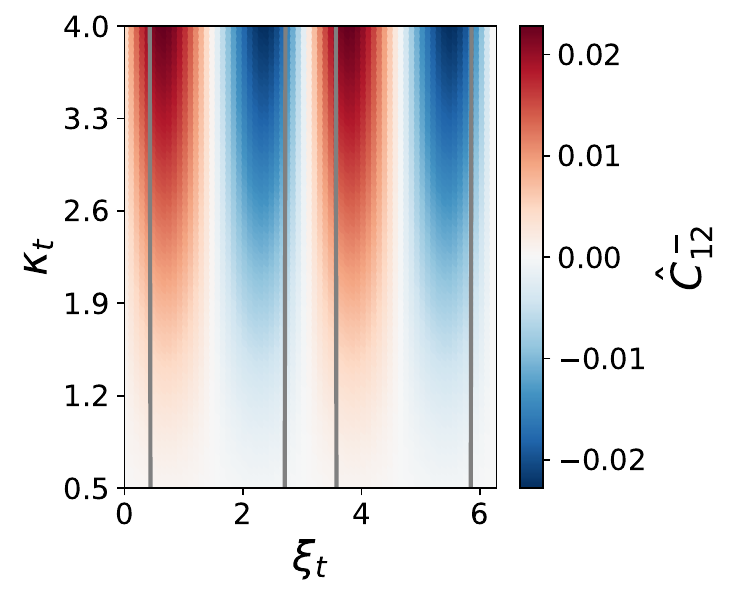}}
    \subfigure[]{\includegraphics[scale=0.45]{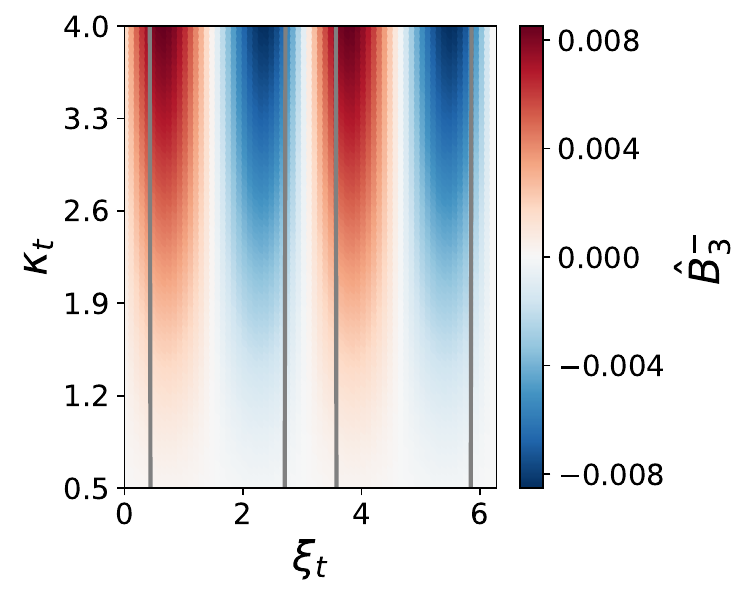}}
    \caption{ Same as Fig.~\ref{fig:XS_C_B_benchmark1}, but for Benchmark 3 with the new physics scale set to $\Lambda=1$ TeV. The grey lines correspond to ``nothingness" in the total cross section. }
\label{fig:XS_C_B_benchmark3}
\end{figure}

\begin{figure}[]
    \subfigure[]{\includegraphics[width=0.4\textwidth,clip]{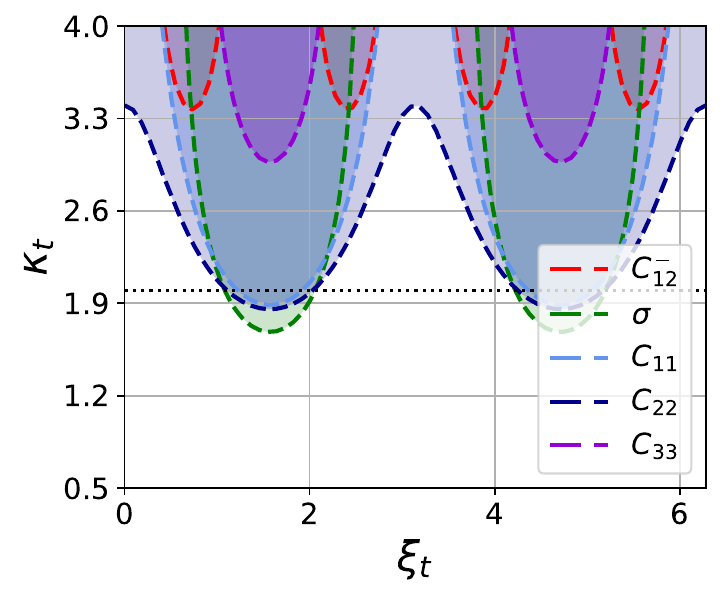}}
    \subfigure[]{\includegraphics[width=0.4\textwidth,clip]{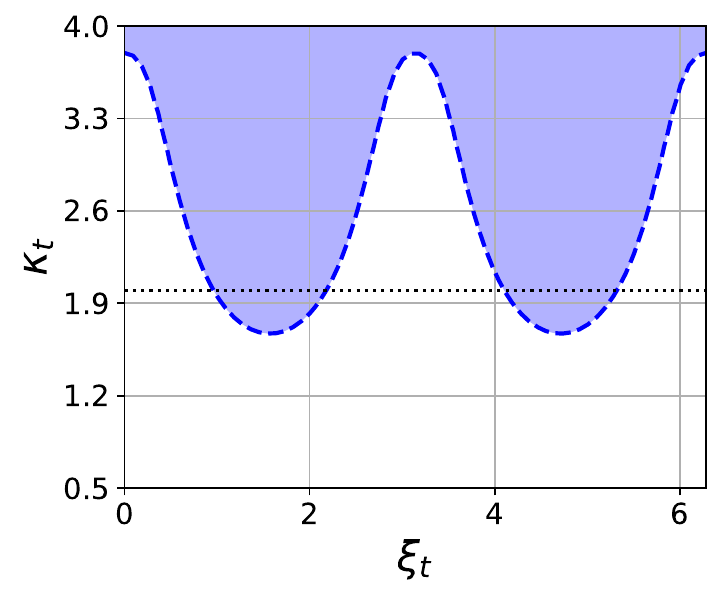}}
    \caption{ Sensitivity estimates for Benchmark 3. (a)  HL-LHC sensitivity projections for each observable at $90~\%$ CL. (b) Combined HL-LHC sensitivity projection at $90~\%$ CL. The new physics scale is taken to be $\Lambda = 1$ TeV. For the cross section, we estimate a factor of 2 improvement in the systematic uncertainty as stated in Table~\ref{tab:uncertainties}. The horizontal dotted black line denotes the demarcation betwen a weakly coupled $\kappa_t/\Lambda < 1/m_S$ and a strongly coupled $\kappa_t/\Lambda > 1/m_S$ EFT.
    }
\label{fig:sensitivity_benchmark3}
\end{figure}

In the third benchmark choice, we take $\kappa_g=0$ so that $S$ is only produced from the top quark loop. The smaller $gg\to S\to t\bar t$ amplitude makes the new-physics-squared term small and the interference effect more important, often leading to a negative contribution to the total cross section as shown in Fig.~\ref{fig:XS_C_B_benchmark3}(a).
Consequently, the experimental constraint from the cross section mostly comes from the dips as shown in Fig.~\ref{fig:sensitivity_benchmark3}(a).
Although interference is dominant in this case, the net polarization asymmetry $ B^-_3$ is very small as shown in Fig.~\ref{fig:XS_C_B_benchmark3}(c). This is because there is only the $\re{F}/3-\re{\tilde{F}}/2$ term when $\kappa_g=0$. Numerically this term is small, which makes $ B^-_3$ about an order of magnitude smaller than usual. Moreover, $ C_{12}^-$ is also small because of the cancellation of the new-physics-squared term and interference term as shown in the Appendix~\ref{app:NP2andINT}.
Therefore, the cross section and CP-even spin correlation are the most relevant observables in this case.

\section{Conclusions}
\label{sec:Conclusion}

\newcommand{\tbd}[1]{\textcolor{red}{[#1]}}

In this work we have studied resonance searches in $gg\to S\to t\bar t$, focusing on how the interference of the signal with the SM QCD background shapes both the $t\bar t$ invariant-mass line shape and the CP-violating spin observables of the $t\bar t$ pair. We considered a scalar $S$ with CP-even and CP-odd couplings to the top quark and to gluons, accounting for both effective dimension-five $Sgg$ contact operators and the top-quark loop. The CP properties of $S$ are then characterized by two phases, $\xi_t$ in the top Yukawa coupling and $\xi_g$ in the bare gluon coupling.

We first showed that sizable interference is generic in this channel. The interference is comparable to or larger than the resonant contribution due to the large QCD $gg\to t\bar t$ background. 
Integrated over an invariant mass window around $m_S$, this interference is negative for any parameter choice. Therefore, depending on the couplings, the scalar can appear as a reduced peak, a pure dip, or leave essentially no imprint on the invariant mass window.
The CP violation observables are studied in terms of the spin density matrix.
Without interference, CP violation manifests itself only as an antisymmetric spin correlation $C_{12}^-$, accessible through the azimuthal-angle asymmetry of the top decay products.  The azimuthal asymmetry is the most common CP-odd observable in heavy scalar searches. It is proportional to $\sin 2\xi_t$ and thus directly probes the CP phase of the top Yukawa coupling.
We point out that the interference with the QCD background adds another independent CP-violating observable, the net polarization asymmetry $B_3^-\equiv B_3^t-B_3^{\bar t}$. Importantly, the polarization asymmetry remains nonzero even for a CP-conserving top Yukawa coupling ($\xi_t=0$) and is directly sensitive to CP violation in the gluon sector.
For the $gg\to S\to t\bar t$ process and its interference with the QCD background,  $C_{12}^-$ and $B_3^-$ are the only two CP-violating  observables at leading order and provide complementary probes of the CP phases in the top and gluon sectors.

We considered three representative benchmark parameter choices to illustrate these features, and we demonstrate the LHC sensitivity using the CMS quantum tomography measurements of the $t\bar t$ spin density matrix with Run-2 data~\cite{CMS:2024zkc}.
In the first and third benchmarks, the interference effect can be larger than the new-physics-squared contribution. With the negative contribution from interference effects, the total cross section can be smaller than the SM prediction and there is a continuous contour in the parameter space where it is indistinguishable from the SM (nothingness), as illustrated in Fig.~\ref{fig:XS_C_B_benchmark1}(a) and Fig.~\ref{fig:XS_C_B_benchmark3}(a).
In the second benchmark choice, the new-physics-squared dominates so that the total cross section is always larger than the SM prediction as highlighted in Fig.~\ref{fig:XS_C_B_benchmark2}(a), and therefore provides a better probe of the parameter space; see Fig.~\ref{fig:sensitivity_benchmark2}(a).
The CP-violating observables are complementary to the total cross section and can close gaps in the parameter space where the cross section does not have sensitivity. In the first two benchmark choices with additional $SGG$ effective coupling, the largest values of both $\hat C_{12}^-$ and $\hat B_3^-$  are about $5\sim10\%$ while $B_3^-$ is more sensitive due to a smaller experimental measurement uncertainty.
The polarization asymmetry $B_3^-$ scales approximately as $\sim \kappa_t\kappa_g \sin(\xi_g-\xi_t)$, and thus provides a sensitive probe except in narrow bands near $\xi_t-\xi_g=0,\pi$; see in Fig.~\ref{fig:sensitivity_benchmark1}(a) and Fig.~\ref{fig:sensitivity_benchmark2}(a). Combining all observables allows to probe most of the parameter space as shown in Figs.~\ref{fig:sensitivity_benchmark1}(c) and ~\ref{fig:sensitivity_benchmark2}(c).
For the third benchmark choice with $\kappa_g=0$,  both the azimuthal and polarization asymmetries are numerically small, hence the cross section and CP-even spin correlations are the most relevant observables.

Overall, the CP-violating spin observables can provide information on the CP properties of the heavy scalar that the cross section cannot.
They can thus serve as additional observables to the cross section in $t \bar t$ resonance hunting.
Along the ``nothingness'' path where the scalar is invisible in the invariant-mass bin, the spin observables generally remain nonzero.
Due to interference effects, two CP-violating observables, the azimuthal asymmetry and polarization asymmetry, probe different couplings of the heavy scalar.
We studied the complementarity between the cross section and CP-violating observables and highlighted scenarios where $t \bar t$ resonance searches can be more effectively conducted with CP-violating observables.

\section*{Acknowledgments}
The work of BB and KC is supported by the U.S. Department of Energy under Grant No. DE–SC0007914.
The work of MC is supported by the National Science
Foundation Graduate Research Fellowship Program. IML is supported in part by the US DOE under Award No DE-SC0024673.

\appendix
\section{Color Decomposition of Helicity Amplitudes for the Process $gg\to t\bar t$}\label{app:ggttAmplitude}

Here, we lay out the color factors for the spin density matrix of the SM process and the interference between signal and background.
Starting from the SM $gg\to t\bar t$ amplitude, we factor out the coupling constant and define the $t/u$-channel amplitudes as 
\newcommand{\pslash}{\slashed{p}}
\newcommand{\eslash}{\slashed{\epsilon}}
\begin{align}
    \mathcal{M}_s &=- \frac{\bar u_3 \gamma_\rho v_4}{\hat s} \epsilon_{1\mu} \epsilon_{2\nu} \left[(p_1-p_2)^\rho g^{\mu\nu}+(p_2-k)^\mu g^{\nu\rho}+(k-p_1)^\nu g^{\mu\rho}\right], \\
    \mathcal{M}_t &= - \bar u_3 \frac{\eslash_1 (\pslash_t+m_t)\eslash_2}{p_t^2-m_t^2} v_4,\\
    \mathcal{M}_u &= - \bar u_3 \frac{\eslash_2 (\pslash_u+m_t)\eslash_1}{p_u^2-m_t^2} v_4,
\end{align}
where $k=-p_3-p_4, p_t=p_2-p_4, p_u=p_1-p_4$. 

The color structure in the SM amplitude is
\begin{equation}
\begin{aligned}
\mathcal{M}\left(g_a g_b \rightarrow t_i \bar{t}_j\right)_{\rm SM} & =g_s^2\left[\left(T^a T^b\right)_{i j} \mathcal{M}_t+\left(T^b T^a\right)_{i j} \mathcal{M}_u+i f^{a b c} T_{i j}^c \mathcal{M}_s\right] \\
& =g_s^2\left[\left\{T^a, T^b\right\}_{i j} \frac{\mathcal{M}_t+\mathcal{M}_u}{2}+i f^{a b c} T_{i j}^c\left(\frac{\mathcal{M}_t-\mathcal{M}_u}{2}+\mathcal{M}_s\right)\right]\\
& =g_s^2\left[ (\frac{1}{N}\delta^{ab}\delta_{ij}+d^{abc}T^c_{ij}) \frac{\mathcal{M}_t+\mathcal{M}_u}{2}+i f^{a b c} T_{i j}^c\left(\frac{\mathcal{M}_t-\mathcal{M}_u}{2}+\mathcal{M}_s\right)\right] \\
    & = g_s^2\left[\frac{1}{N} \delta^{ab}\delta_{ij} \mathcal{A}^{\rm sing}_{\rm SM} +d^{abc}T^c_{ij}\mathcal{A}^{\rm sym}_{\rm SM}+i\,f^{abc}T^c_{ij}\mathcal{A}^{\rm asym}_{\rm SM}\right].
\end{aligned}
\end{equation}
In fact, we have~\cite{Cheng:2024btk}
\begin{equation}
    \frac{\mathcal{M}_t-\mathcal{M}_u}{2}+\mathcal{M}_s=\beta \cos\theta \frac{\mathcal{M}_t+\mathcal{M}_u}{2}.
\end{equation}
Therefore, $\ASM=\mathcal{A}_{\rm SM}^{\rm sym}= \mathcal{A}^{\rm asym}_{\rm SM} / (\beta \cos\theta)$ the helicity amplitudes of the color octet part are same with the color singlet part, also given by Table~\ref{tab:amplitudes}.
The unnormalized $t\bar t$ spin density matrix, averaging the initial state and summing over the final state color ($N=3$), is given by
\begin{equation}
    \overline{\sum} \mathcal{M}_{\rm SM}\mathcal{M}^\dagger_{\rm SM} = \frac{g_s^4}{(N^2-1)^2}\left(  \frac{N^4-3N^2+2}{2N} +  \beta^2c_\theta^2 \frac{N(N^2-1)}{2} \right) \ASM (\ASM)^\dagger.
\end{equation}
The new physics amplitude is given by
\begin{align}
    i \mathcal{M}_{\rm NP} &= 
        i \delta^{ab}\delta_{ij} {\frac{\alpha_s}{\pi}}\left[\frac{c_g'}{\Lambda} \left(p_1^\nu p_2^\mu-(p_1\cdot p_2)g^{\mu\nu}\right) -  \frac{\tilde{c}_g'}{\Lambda} \epsilon^{\mu\nu\sigma\rho}p_{1\sigma}p_{2\rho}\right] \frac{i}{\hat s-m_S^2+im_S\Gamma_S} \frac{iv}{\sqrt{2}\Lambda}\bar u(p_t) (c_t+i\tilde{c}_t\gamma_5)v(p_{\bar t}) \nonumber\\
        &= i \frac{\alpha_s \delta^{ab}\delta_{ij}}{\pi}  \frac{\hat s}{\hat s-m_S^2+im_S\Gamma_S} \mathcal{A}_{\rm NP}
\end{align}
and the $gg\to t\bar t$ production density matrix with both the SM and new physics contributions is
\begin{align}
    R^{gg}=\overline{\sum} \mathcal{M}\mathcal{M}^\dagger=& \frac{4\pi^2 \alpha_s^2}{(N^2-1)^2}\left(  \frac{N^4-3N^2+2}{2N} +  \beta^2c_\theta^2 \frac{N(N^2-1)}{2} \right) \overline{\sum}\ASM (\ASM)^\dagger \nonumber\\
    &+\frac{1}{(N^2-1)} \alpha_s^2   \overline{\sum}\left[ \ASM\left(\frac{\hat s}{\hat s-m_S^2+im_S\Gamma_S}\mathcal{A}_{\rm NP}\right)^\dagger+\left(\frac{\hat s}{\hat s-m_S^2+im_S\Gamma_S}\mathcal{A}_{\rm NP}\right) (\ASM)^\dagger\right] \nonumber\\
    &+ \frac{N}{4(N^2-1)}\left(\alpha_s\over \pi\right)^2 \left|\frac{\hat s}{\hat s-m_S^2+im_S \Gamma_S}\right|^2 \overline{\sum}\mathcal{A}_{\rm NP}\mathcal{A}_{\rm NP}^\dagger.
\end{align}

The complete $t\bar t$ density matrix also includes contribution from the $q\bar q\to t\bar t$ process and is given by
\begin{equation}
    R(\hat s) = \frac{dL^{gg}}{d\tau} R^{gg} + \frac{dL^{q\bar q}}{d\tau} R^{q\bar q}.
\end{equation}
The spin density matrix of $q\bar{q}\rightarrow t\bar{t}$ is given by
\begin{eqnarray}
R^{q\bar q} = \frac{g_s^4}{N^2}\frac{N^2-1}{4} \overline{\sum}\mathcal{M}\mathcal{M}^{\dagger}, \quad
     \mathcal{M} = -\frac{1}{\hat{s}}\bar{v}_2\gamma^\mu u_1\bar{u}_3\gamma_\mu v_4 .
\end{eqnarray}

\section{Individual Contributions From Interference and New-Physics-Squared Terms}\label{app:NP2andINT}

The total cross section and azimuthal asymmetry $C_{12}^-$ can receive contributions from both the new-physics-squared term and the interference term. These two contributions often cancel each other.
For comparison, we show individual contributions from the new-physics-squared and the interference in the cross section and CP-violating spin correlation observables for our three benchmark choices.

\begin{figure}[H]
\centering
    \subfigure[]{\includegraphics[scale=0.5]{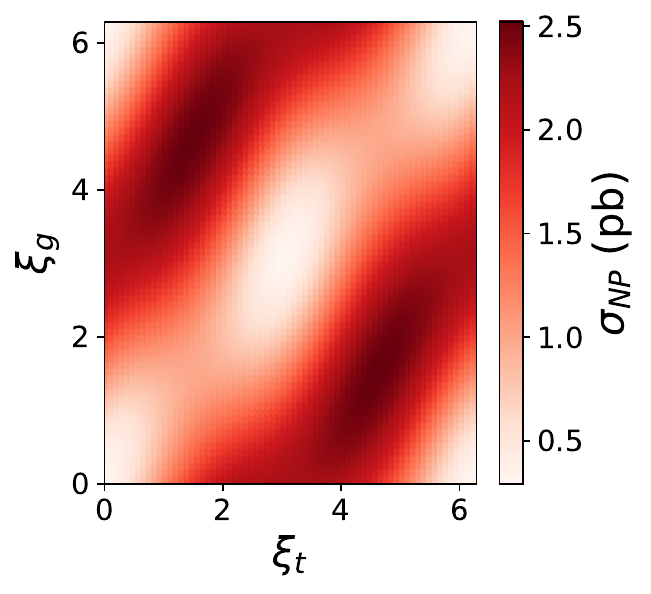}}
    \subfigure[]{\includegraphics[scale=0.5]{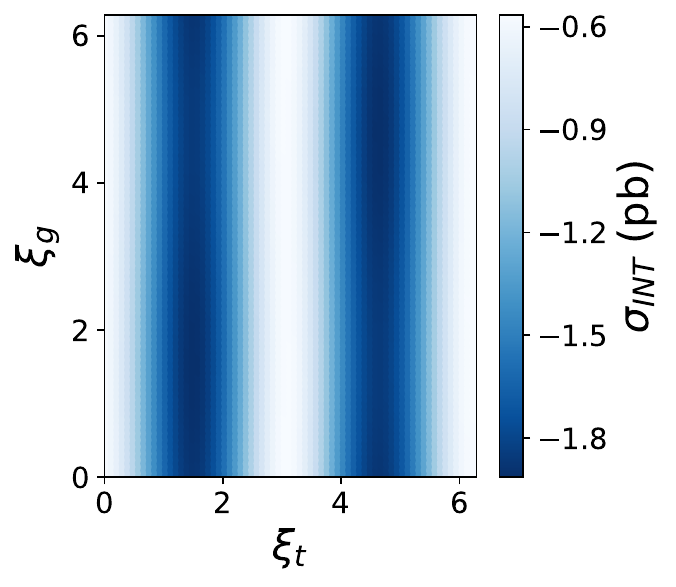}}
    \caption{ Benchmark 1 cross sections for (a) the new-physics-squared and (b) interference in the invariant mass bin 490~GeV $< m_{t\bar{t}} <$ 510~GeV. }
    \label{fig:XS_benchmark1}
\end{figure}

\begin{figure}[H]
\centering
    \subfigure[]{\includegraphics[scale=0.5]{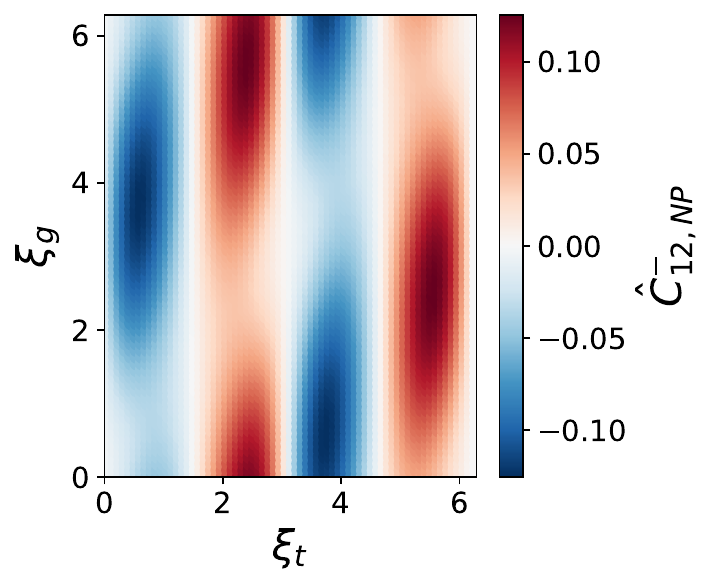}}
    \subfigure[]{\includegraphics[scale=0.5]{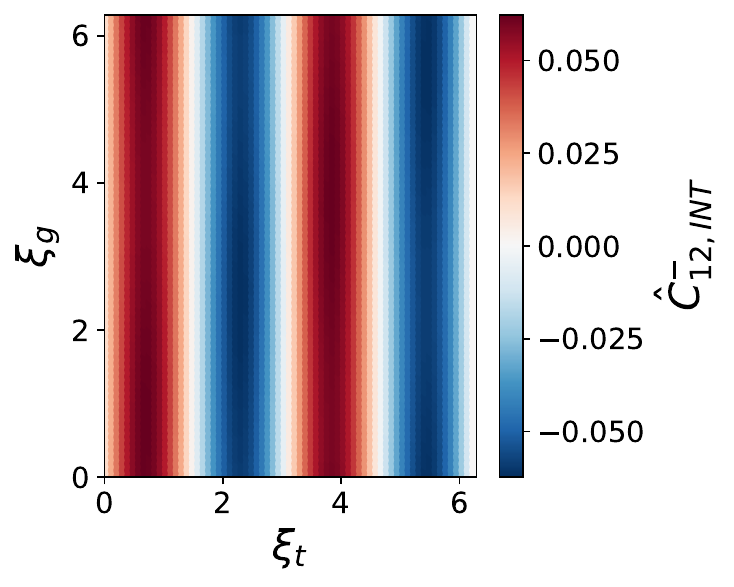}}
    \caption{ Benchmark 1 CP violating spin correlation observable for (a) new-physics-squared and (b) interference. }
\label{fig:Cij_benchmark1}
\end{figure}

\begin{figure}[H]
\centering
    \subfigure[]{\includegraphics[scale=0.5]{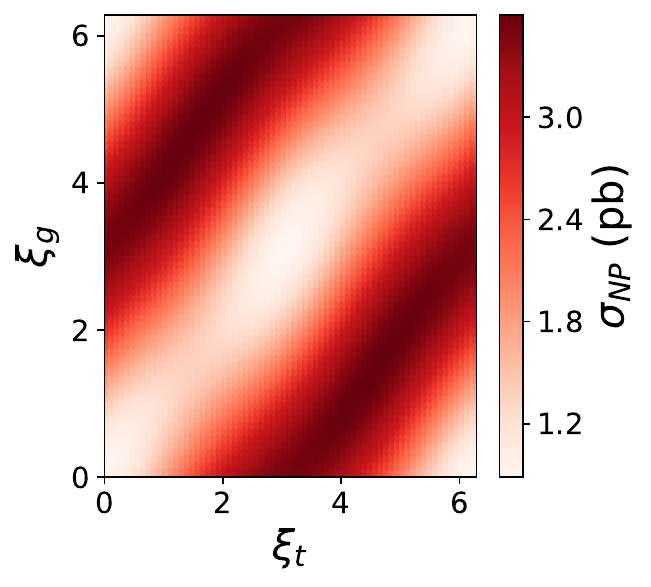}}
    \subfigure[]{\includegraphics[scale=0.5]{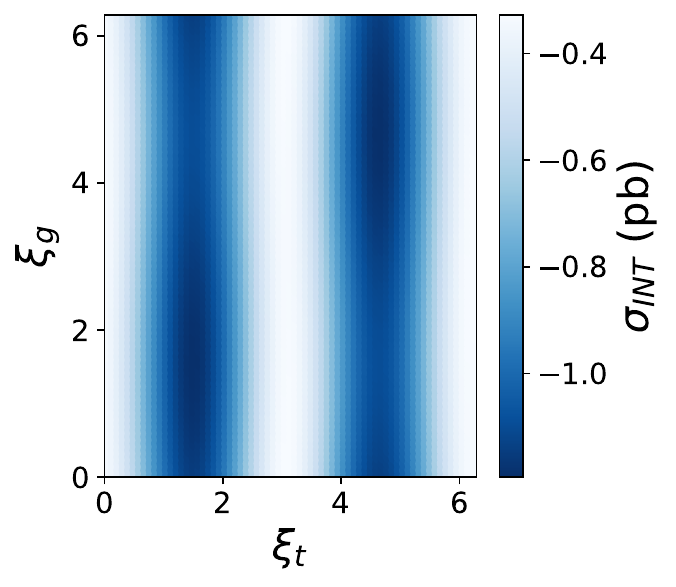}}
    \caption{ Benchmark 2 cross sections for (a) the new-physics-squared and (b) interference.}
\label{fig:XS_benchmark2}
\end{figure}

\begin{figure}[H]
\centering
    \subfigure[]{\includegraphics[scale=0.5]{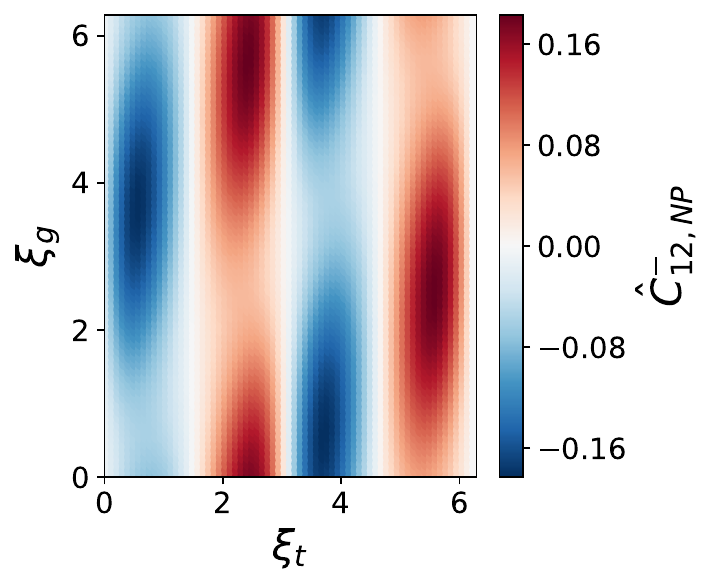}}
    \subfigure[]{\includegraphics[scale=0.5]{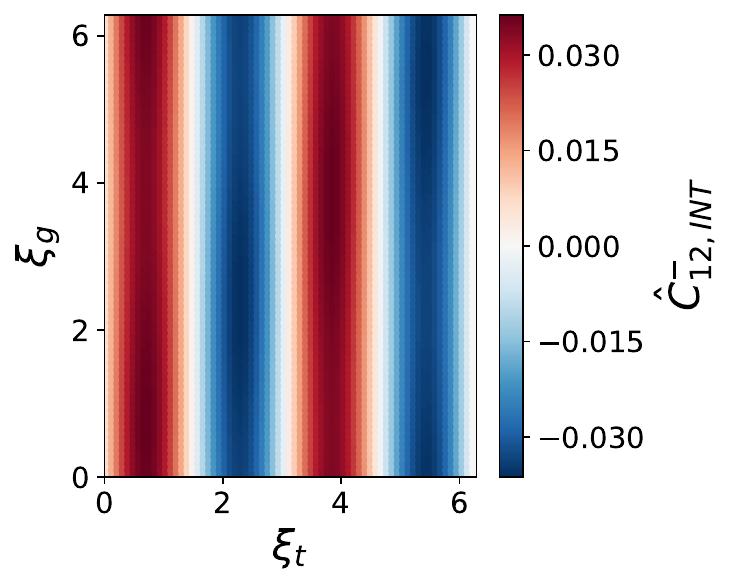}}
    \caption{ Benchmark 2 CP violating spin correlation observable for (a) new-physics-squared and (b) interference. }
\label{fig:Cij_benchmark2}
\end{figure}

\begin{figure}[H]
\centering
    \subfigure[]{\includegraphics[scale=0.5]{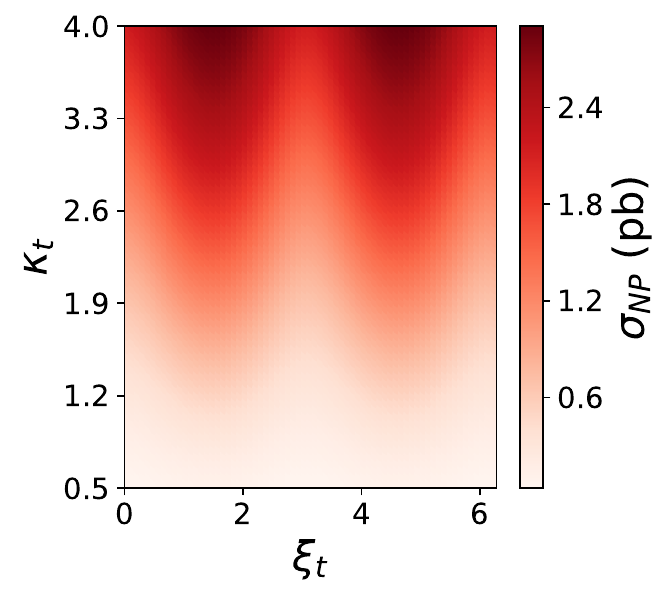}}
    \subfigure[]{\includegraphics[scale=0.5]{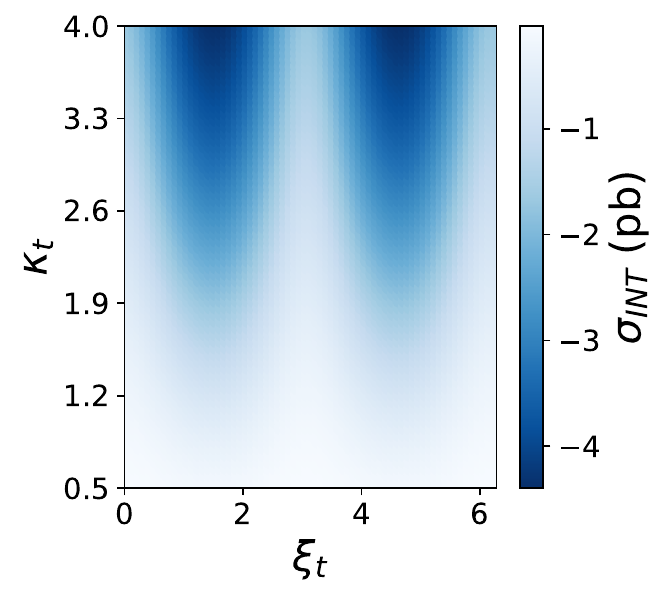}}
    \caption{ Benchmark 3 cross sections for (a) the new-physics-squared and (b) interference. }
\label{fig:XS_benchmark2}
\end{figure}

\begin{figure}[H]
\centering
    \subfigure[]{\includegraphics[scale=0.5]{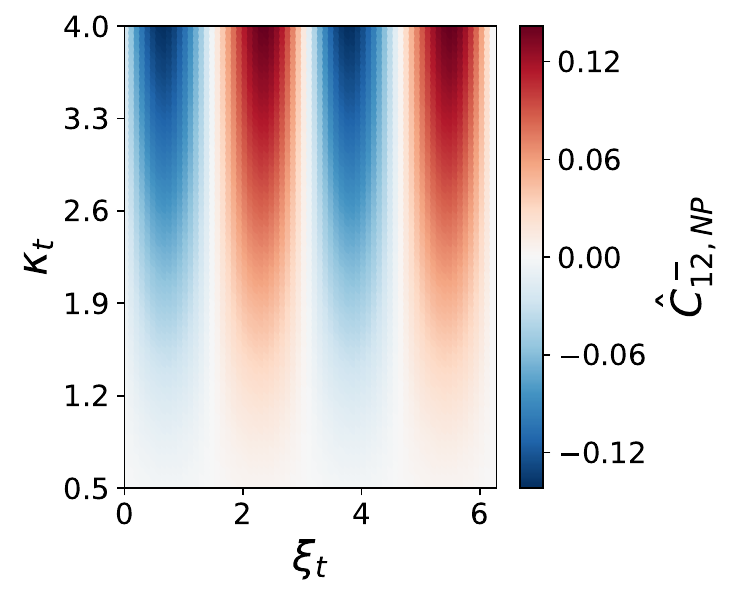}}
    \subfigure[]{\includegraphics[scale=0.5]{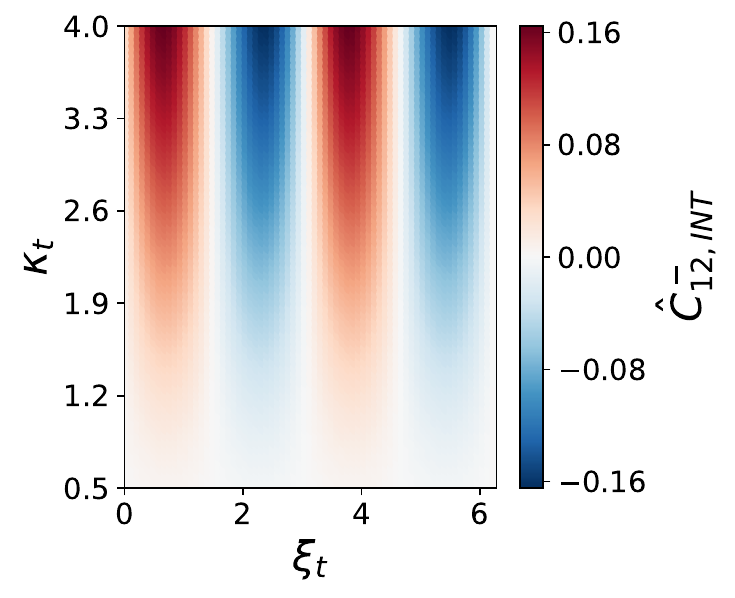}}
    \caption{  Benchmark 3 CP violating spin correlation observable for (a) new-physics-squared and (b) interference.}
\label{fig:Cij_benchmark1}
\end{figure}

\section{Additional Components of the $t\bar{t}$ Spin Correlation Matrix}\label{app:otherCij}
For completeness, we provide the unnormalized diagonal entries of the $t\bar{t}$ spin correlation matrix in the helicity basis for the SM, the new-physics-squared, and the interference. For the SM, we find
\begin{eqnarray}
    \bar{C}^{gg}_{11} &=& \frac{2\alpha_s^2\pi^2}{3\beta^3}\left(\beta(66 - 87\beta^2 + 31\beta^4) + 2(-33+51\beta^2-19\beta^4+\beta^6)\tanh^{-1}(\beta)\right), \\
    \bar{C}^{gg}_{22} &=& \frac{2\alpha_s^2\pi^2}{3\beta}\left( \beta(-41+31\beta^2) + 2(17-18\beta^2 + \beta^4)\tanh^{-1}(\beta) \right), \\
    \bar{C}^{gg}_{33} &=& -\frac{2\alpha_s^2\pi^2}{3\beta^3}\left(\beta(66-37\beta^2+31\beta^4) + 2(-33 + 33\beta^2-17\beta^4+\beta^6)\tanh^{-1}(\beta) \right).
\end{eqnarray}
\begin{eqnarray}
    \bar{C}^{q\bar{q}}_{11} &=& \frac{128 \alpha_s^2\pi^2}{27}(2-\beta^2), \\
    \bar{C}^{q\bar{q}}_{22} &=& -\frac{128 \alpha_s^2 
    \pi^2}{27}\beta^2, \\
    \bar{C}^{q\bar{q}}_{33} &=& \frac{128 \alpha_s^2\pi^2}{27}(\beta^2+1).
\end{eqnarray}
The new-physics-squared diagonal entries are given by
\begin{eqnarray}
    \bar{C}_{11} &= &\bar{C}_{22} = 
    a_{\rm NP}\frac{\hat{s}^2}{\left((\hat{s}-m_S^2)^2 + m_S^2\Gamma_S^2\right)}\left(\beta^2c_t^2 - \tilde{c}_t^2\right)\left( |c_g'|^2 + |\tilde{c}_g'|^2\right), \\
    \bar{C}_{33} &=& 
    -a_{\rm NP}\frac{\hat{s}^2}{\left((\hat{s}-m_S^2)^2 + m_S^2\Gamma_S^2\right)}\left(\beta^2c_t^2 + \tilde{c}_t^2\right)\left( |c_g'|^2 + |\tilde{c}_g'|^2\right),
\end{eqnarray}
while the interference contributions are given by
\begin{eqnarray}
    \bar{C}_{11} &=& \bar{C}_{22}= - a_{\rm INT} \left( \frac{\hat{s}(\hat{s}-m_S^2)}{(\hat{s}-m_S^2)^2 + m_S^2\Gamma_S^2}( \tilde{c}_t\re{\tilde{c}_g'} - \beta^2 c_t \re{c_g'} ) + \frac{\hat{s} m_S\Gamma_S}{(\hat{s}-m_S^2)^2 + m_S^2\Gamma_S^2}(\tilde{c}_t\im{\tilde{c}_g'} - \beta^2c_t\im{c_g'} ) \right), \qquad\\
    \bar{C}_{33} &=& -a_{\rm INT}\left(  \frac{\hat{s}(\hat{s}-m_S^2)}{(\hat{s}-m_S^2)^2 + m_S^2\Gamma_S^2} (\beta^2 c_t\re{c_g'} + \tilde{c}_t\re{\tilde{c}_g'} ) + \frac{\hat{s}m_S\Gamma_S}{(\hat{s}-m_S^2)^2 + m_S^2\Gamma_S^2}(\beta^2c_t\im{c_g'} + \tilde{c}_t\im{\tilde{c}_g'}).
    \right).
\end{eqnarray}

\bibliographystyle{apsrev4-1} \bibliography{ref}

\end{document}